\documentclass[a4paper,11pt]{article}
\pdfoutput=1 
\usepackage[T1]{fontenc} % if needed
\usepackage[utf8]{inputenc}
\usepackage{graphicx, multirow}
\usepackage{subcaption}
\usepackage{float}
\usepackage{bm}
\usepackage{braket}
\usepackage{amsmath}
\usepackage{amssymb}
\usepackage{enumitem} 
\usepackage{booktabs}
\usepackage{latexsym}
\usepackage{slashed}
\usepackage{color, xcolor}
\usepackage{graphicx}
\usepackage[normalem]{ulem}
\definecolor{orange}{cmyk}{0,0.5,1,0}
\usepackage{verbatim}
\usepackage{relsize} % Required for \mathlarger
\usepackage{rotating}
\usepackage{cancel}
\usepackage{caption}
\usepackage{hyperref}
\usepackage{lineno}
\usepackage{makecell,cite}
\usepackage[normalem]{ulem} %
\usepackage{tikz}
\usetikzlibrary{positioning, arrows.meta}
\hypersetup{
   colorlinks=true,     % false: boxed links; true: colored links
   linkcolor=blue,      % color of internal links
   citecolor=red,       % color of links to bibliography
   filecolor=magenta,   % color of file links
   }
\newcommand{\met}{$\cancel E_T$}

\newcommand{\beq}{\begin{equation}}
\newcommand{\eeq}{\end{equation}}
\newcommand{\bea}{\begin{eqnarray}}
\newcommand{\eea}{\end{eqnarray}}

\begin{document}
%\title{}  
%\author{}
%\affiliation{}
%\author{}
%\affiliation{} 
%\author{}
%\affiliation{} 
%---------------------------------------
\begin{center}

%{\large \bf Probing FCNC couplings with manifold learning using $t$-SNE and UMAP} \\
%OR \\ 
%{\large \bf Manifold Learning for Top-to-Charm Higgs FCNC Searches} \\
%OR \\ 
%{\large \bf Boosting Top-to-Charm Higgs Sensitivity with Manifold Learning} \\
{\large \bf Boosting Top-to-charm Higgs decays with Manifold Learning} \\

\vskip 0.6cm
Amandip De$^{a}$\footnote{amandip.d@srmap.edu.in },
Amit Chakraborty$^{a}$\footnote{amit.c@srmap.edu.in } 
\vskip 0.6cm
{$^a$  Department of Physics, SRM University-AP, Amaravati 522240, Andhra Pradesh, India}\\

\end{center}
\vskip 0.3cm
%%%%%%%%%%%%%%%%%%%%%%%%%%%%%%%%%%%%%%%%
%\maketitle
%\linenumbers 

%%-------------------- Document begins --------------------%%
%\newpage
%\setcounter{footnote}{0}
%%%%%%%%%%%%%%%%%%%%%%%%%%%%%%%%%%%%%%%%%%%%%%%

\begin{abstract}
%Flavor-changing neutral currents (FCNCs) provide a sensitive probe of physics beyond the Standard Model, while their highly suppressed rates make their identification at the LHC particularly challenging. We present a mostly unsupervised machine-learning framework for probing the FCNC decay $t\to cH$, with $H\to b\bar b$, using high-dimensional jet substructure and displaced-track observables. The analysis combines nonlinear dimensionality-reduction techniques, $t$-distributed stochastic neighbor embedding (t-SNE) and uniform manifold approximation and projection (UMAP), with supervised classification and unsupervised clustering. A set of 32 observables incorporating jet substructure, heavy-flavour content, displaced-track and secondary-vertex information, and energy-correlation observables is used to construct a two-dimensional representation of the event space. We show that the resulting representations retain substantial signal-background information despite the strong dimensionality reduction, with a \texttt{LightGBM} classifier trained only on the two-dimensional coordinates achieving AUC values of approximately 0.90 and 0.94 for t-SNE and UMAP, respectively. The geometric structure of the representations is further investigated by using clustering and feature-association studies to identify signal-enriched regions in the low-dimensional space. We find that the High-Luminosity LHC can exclude branching ratios down to roughly 0.01\% for the rare decay of a top quark into a charm quark and a Higgs boson.

Flavor-changing neutral currents (FCNCs) serve as a sensitive probe of physics beyond the Standard Model, though heavily suppressed rates make them difficult to isolate at the LHC. We introduce a predominantly unsupervised machine-learning framework to search for the rare FCNC decay $t\to cH$ (with $H\to b\bar b$) using high-dimensional jet substructure and displaced-track observables. Our approach integrates nonlinear dimensionality reduction, specifically $t$-distributed stochastic neighbour embedding (t-SNE) and uniform manifold approximation and projection (UMAP), with supervised classification and unsupervised clustering. Using observables capturing jet substructure, heavy-flavor content, displaced tracks, secondary vertices, and energy correlations, we project the event space into a two-dimensional embedding. Despite this aggressive reduction, the low-dimensional representations preserve substantial signal-to-background discrimination; a \texttt{LightGBM} classifier trained solely on the two-dimensional coordinates reaches AUC scores of roughly 0.90 for t-SNE and 0.94 for UMAP. We further examine the geometric structure of these embeddings through clustering and feature-association analyses to pinpoint signal-enriched regions. Ultimately, our results indicate that the High-Luminosity LHC can exclude branching ratios for this rare top-to-charm-plus-Higgs decay down to approximately 0.01\%.   
\end{abstract}

\newpage
\vskip 1.5cm
%%%%%%%%%%%%%%%%%%%%%% Table of contents %%%%%%%
\hrule
\tableofcontents
\vskip 0.5 cm
\hrule

%%%%%%%%%%%%%%%%%%%%%%%%%%%%%%%%%%%%%%%%%%%%%%%
%\newpage

\section{Introduction}  \label{intro}
Searches for physics beyond the Standard Model (BSM) increasingly rely on identifying subtle deviations from Standard Model (SM) expectations in high-dimensional data. Many well-motivated BSM scenarios, including models with Flavor-Changing Neutral Currents (FCNCs), Leptoquarks (LQs), predict small cross-sections, rare final states, and kinematic features that are not easily isolated by traditional cut-based analyses or low-dimensional projections. FCNCs of the top quark are a prime example that arises only at the loop level in SM and are further suppressed by the GIM mechanism, hence $\mathcal{B}(t\to cH)\simeq 10^{-13}$--$10^{-15}$~\cite{Eilam:1990zc,Mele:1998ag,Zhang:2013xya}. Many extensions of SM enhance this rate by orders of magnitude, e.g. 2DHM without natural flavour conservation, where $\mathcal{B}(t\to cH)$ can reach $\sim 10^{-3}$
\cite{Eilam:1990zc,Aguilar-Saavedra:2004mfd,ATLAS:2018jqi,Snowmass:2013top}. Any observation of $t\to qH$ would therefore be an unambiguous sign of physics beyond the SM (BSM), and a null result constrains the flavour structure of the Higgs sector.

ATLAS and CMS have searched for $t\to qH$ ($q=u,c$) in $t\bar t$ and $tH$ production using the $H\to b\bar b$, $\gamma\gamma$, $\tau^+\tau^-$ and multilepton final states. The Run-1 and early Run-2 searches reached $\mathcal{B}\sim\mathcal{O}(10^{-3}$--$10^{-2})$\cite{CMS:2017bhz,ATLAS:2018jqi}. With the full Run-2 dataset, the individual 95\% CL limits on $\mathcal{B}(t\to cH)$ are
$0.12\%$ (ATLAS, $H\to b\bar b$)~\cite{ATLAS:2022bb},
$0.094\%$ (ATLAS, $H\to\tau\tau$)~\cite{ATLAS:2022tautau},
$0.043\%$ (ATLAS, $H\to\gamma\gamma$)~\cite{ATLAS:2023gg},
and $0.094\%$ (CMS, $H\to b\bar b$)~\cite{CMS:2021bb}.
Combinations reach $0.058\%$ in ATLAS~\cite{ATLAS:2023gg} and
$0.037\%$ in CMS~\cite{CMS:2024ss}. These searches rely heavily on multivariate techniques: for instance, the CMS $H\to b\bar b$ analysis uses deep neural networks for event reconstruction and boosted decision trees for signal extraction~\cite{CMS:2021bb}. 
Modern deep learning in top FCNCs includes  Geodesic-Aware GNN (GA-GNN) for $t \to q H$ \cite{Fuks:2026onk}, graph-attention networks and transformers for $t\to q\gamma$~\cite{Fuks:2025dl},
transformer-based jet--parton assignment for $tqg$ interactions~\cite{tqg:2025}, 
parametrized networks exploiting on-shell interference for $tcZ$~\cite{tcZ:2023}, 
and classification for trilepton four-fermion FCNC operators~\cite{Bostanabad:2025}. All of these are \emph{supervised} analyses which require an explicit signal hypothesis and labeled simulation.

Supervised classifiers are powerful, but their performance depends on how well the signal model and the simulated backgrounds describe the data. This can limit their applicability in exploratory searches, where the true signal structure may be unknown or poorly modeled and motivates complementary methods such as unsupervised, weakly supervised and anomaly-detection methods to be used in experimental analyses~\cite{Farina:2018fyg,Collins:2021nxn,ATLAS:2020iwa,ATLAS:2023ixc,
LHCO:2021,Karagiorgi:2021ngt,Feickert:2021ajf}. 

Dimensionality reduction (DR) offers a powerful framework in this regard. Linear methods such as principal component analysis (PCA) cannot capture nonlinear correlations among substructure, flavor and kinematic observables. Nonlinear manifold-learning algorithms such as $t$-distributed stochastic neighbor embedding ($t$-SNE)~\cite{vanderMaaten2008} and uniform manifold approximation and projection (UMAP)~\cite{McInnes2018} etc., map the data onto 2/3 dimensions while preserving local neighborhoods, which makes the data's geometric structure visible and open to interpretation. In HEP, such embeddings have mostly been used to visualize representations learned by neural networks more recently~\cite{Park:2022zov,Dillon:2022tmm,DAgnolo:2025qqr}. We have done a systematic study that uses $t$-SNE and UMAP embeddings of reconstructed collider events directly to define signal-enriched regions for a rare top FCNC decay. DR methods are also prone to create spurious clusters, distorted distances, loss of global structure and sensitivity to hyperparameters and initialization~\cite{Wattenberg:2016,Becht:2019,McInnes2018}. We therefore treat the embeddings as tools for interpretation and region definition and validate them with quantitative cross-checks.

In this work we study the decay $t\to cH$ with $H\to b\bar b$ which offers a distinctive handle in the boosted regime, where the
decay products of a top quark with $p_T^t >350$~GeV are collimated into a single large-radius jet. Such a signal top jet then contains a $b\bar b$ pair with invariant mass close to $m_H$ together with a charm-initiated subjet. This gives rise to extra heavy-flavor hadrons leaving a high multiplicity of displaced tracks and secondary vertices (SVs). The dominant irreducible background is SM top production with $t\to bW$, $W\to cs$, which mimics the signal in kinematics and jet multiplicity but contains no
resonant $b\bar b$ system. We take a representation learning approach by combining jet-substructure, heavy-flavour-tagging, displaced-track, secondary-vertex and energy-correlation observables into a high dimensional description of the candidate top jet, and ask whether a nonlinear embedding fitted without class labels can organize events into physically meaningful regions. The embeddings are fitted on signal, $tbW$ background and QCD multijet events, so that the learned geometry can also account for purely hadronic topologies. This extends our earlier use of self-organizing maps for the same purpose~\cite{Chowdhury:2025mul}.

We find that 2D $t$-SNE and UMAP embeddings retain most of the discriminating information of the full feature space. A classifier trained on the embedding coordinates alone reaches AUC values of about 0.90 and 0.94, respectively. The embedding geometry can be interpreted physically, since the signal-enriched regions coincide with high $b$-jet multiplicity, a $b\bar b$ pair mass near $m_H$ and enhanced displaced-vertex activity. Unsupervised clustering of the embedding isolates these regions in a stable way which is evident from cluster analysis. This provides the basis for defining complementary signal selections that improve signal--background separation of our previous study and yield HL-LHC projections for $\mathcal{B}(t\to cH) = 0.05\%$ at the level of $\sim 4.18 \sigma$.

The remainder of this paper is organized as follows. Section~\ref{sec:2} describes the signal and background processes, event generation and detector-level reconstruction along with the input observables and feature selection. Section~\ref{sec:ml_model} reviews the $t$-SNE and UMAP algorithms and their configuration and relates the embedding geometry to the input features. Section~\ref{sec:results} presents the classifier and cluster analyses, the resulting signal regions and the projected HL-LHC sensitivity. We summarize and discuss future directions in Section~\ref{sec:summary}.

\section{The Signal Process and Reconstructed Inputs}
\label{sec:2}

This section describes the theoretical framework of the analysis, including the effective Lagrangian and the decay process under study, followed by the reconstruction procedure used to identify the final-state objects. We also discuss the reconstructed high-level observables that are used to train the classifiers.

\subsection{Details of the Lagrangian and decay}
In an effective field theory framework, the FCNC couplings of the top to Higgs boson and up-type quarks ($u_i = u, c$) can be parametrized by augmenting the SM Lagrangian with the interaction terms \cite{Kao:2011aa}, 
\begin{equation}
    \mathcal{L} = \kappa_{utH} \bar{t}Hu + \kappa_{ctH} \bar{t}Hc + h.c.
\end{equation} 
where $H$ denotes the observed CP-even Higgs boson and $\kappa_{utH}$ and $\kappa_{ctH}$ parameters control the $t - u_i -H$ coupling\footnote{The UFO model is available at \url{https://cp3.irmp.ucl.ac.be/projects/feynrules/wiki/TFCNC}}. The presence of non-zero $\kappa_{ctH}$ (set to 1) induces $t-c-H$ interaction, which can be incorporated in production and decay. We concentrate only on the decay $t \to cH$ in the boosted regime with the Higgs subsequently decaying to $b\bar{b}$. The branching ratio $B(t\to cH)$ is treated as a free parameter, enabling us to probe deviations from the SM expectation as well as direct comparison with experimental limits. The dominant irreducible background arises from SM top decay $t \to b W, W \to c s$, while QCD ($pp \to j j$) events can also mimic the signal through multiple jets and heavy-flavor components. The list of signal and background processes is given in Tab.~\ref{tab:process}, where the datasets C and E are collectively denoted for $tch$ processes, while A as QCD, and B and D as $tbw$ events. 
% \begin{equation}
% \begin{aligned}
% & \mathcal{L}_{F C N C}=\sum_{q=u, c} \frac{g_s}{2 m_t} \bar{q} \lambda^a \sigma^{\mu \nu}\left(\zeta_{q t}^L P^L+\zeta_{q t}^R P^R\right) t G_{\mu \nu}^a-\frac{1}{\sqrt{2}} \bar{q}\left(\eta_{q t}^L P^L+\eta_{q t}^R P^R\right) t H- \\
% & -\frac{g_W}{2 c_W} \bar{q} \gamma^\mu\left(X_{q t}^L P_L+X_{q t}^R P_R\right) t Z_\mu+\frac{g_W}{4 c_W m_Z} \bar{q} \sigma^{\mu \nu}\left(K_{q t}^L P_L+K_{q t}^R P_R\right) t Z_{\mu \nu}+ \\
% & \quad+\frac{e}{2 m_t} \bar{q} \sigma^{\mu \nu}\left(\lambda_{q t}^L P_L+\lambda_{q t}^R P_R\right) t A_{\mu \nu}+H . c .
% \end{aligned}
% \end{equation}

% \tcr{Give details of the UFO and relevant interactions.}

\begin{table}[htb!]
\centering
\begin{tabular}{>{\raggedright\arraybackslash}p{3.5cm}|>{\raggedright\arraybackslash}p{8cm}|>{\raggedright\arraybackslash}p{4cm}}
\toprule
\textbf{Dataset} & \textbf{Process} & $\sigma$ (fb)\\
\midrule
Dataset A (SM) & 
$pp \rightarrow j j$ $(p_T^j > 350$ GeV) & $4 \times 10^{-6}$\\
\midrule 
Dataset B (SM) & 
$pp \rightarrow Wt$ $(p_T^t > 350$ GeV), $W \rightarrow \mu \nu_\mu$; $t \rightarrow bW$, $W \rightarrow cs$ & 15.31\\
\midrule
Dataset C (BSM) & 
$pp \rightarrow Wt$ $(p_T^t > 350$ GeV), $W \rightarrow \mu \nu_\mu$; $t \rightarrow cH$, $H \rightarrow b\bar{b}$ & 28.71 $\times ~\mathcal{BR}(t \to cH)$\\
\midrule
% Dataset D (BSM) & 
% $pp \rightarrow Wt$ $(p_T^t > 500$ GeV), $W \rightarrow \mu \nu_\mu$; $t \rightarrow cH$, $H \rightarrow WW^*$, $W \rightarrow jj$ \\
% \midrule 
% Dataset E (BSM) & 
% $pp \rightarrow Wt$ $(p_T^t > 500$ GeV), $W \rightarrow \mu \nu_\mu$; $t \rightarrow cH$, $H \rightarrow ZZ^*$, $Z \rightarrow jj$ \\
Dataset D (SM) & 
$pp \rightarrow t\bar{t}$ $(p_T^t > 350$ GeV), $t \rightarrow bW$, $W \rightarrow \mu\nu_\mu$; $\bar{t} \rightarrow bW$, $W \rightarrow jj$ & 589.35\\
\midrule 
Dataset E (BSM) & 
$pp \rightarrow t\bar{t}$ $(p_T^t > 350$ GeV), $t \rightarrow bW$, $W \rightarrow \mu\nu_\mu$; $\bar{t} \rightarrow cH$, $H \rightarrow b\bar{b}$ & 520.01 $\times ~\mathcal{BR}(t\to cH)$\\
\bottomrule
\end{tabular}
\caption{Signal and background processes considered in the SM and BSM scenarios, together with their corresponding cross sections ($\sigma$) at $\sqrt{s}=13~\mathrm{TeV}$. The signal cross sections are evaluated assuming $\mathcal{BR}(t\to cH)=1$, which is used as a reference and subsequently varied to obtain the sensitivity for different branching fractions.}
\label{tab:process}
\end{table}

\subsection{Reconstruction procedure}
We generate hard-scattering events at leading order (LO) in $\alpha_s$ using \texttt{MadGraph5\_aMC@NLO} (version 3.4.1) \cite{Alwall:2014hca}. The subsequent decays of desired particles are handled with \texttt{MadSpin}, ensuring the preservation of spin correlations. The proton-proton collision energy is set to $\sqrt{s}=13$ GeV, while both the renormalization and factorization scales are fixed to $M_Z$. We employ the \texttt{NNPDF23\_lo\_as\_0130\_qed} \cite{NNPDF:2014otw} parton distribution functions throughout the event generation. The parton-level events are interfaced with \texttt{PYTHIA8} (version 8.313) \cite{Bierlich:2022pfr} to simulate initial- and final-state radiation, parton showering, and hadronization effects. The resulting \texttt{HepMC} \cite{Dobbs:2001ck} output is then processed with \texttt{Delphes} (version 3.5.0) \cite{deFavereau:2013fsa} to incorporate detector effects. We modify the default CMS detector card to include track smearing and primary vertex identification, as implemented in our updated configuration card \cite{delphes_card}, details of which are discussed below. 

To realistically simulate the finite resolution of track measurements in an actual collider environment, track smearing based on track parameters $d_0, d_Z, \Vec{p}, \theta, \phi$ \cite{CMS:2014pgm} is applied. Here $d_0$ is the distance of closest approach of the track to the truth primary vertex (PV) in the transverse plane called transverse impact parameter, and $d_z$ represents the longitudinal impact parameter which is distance $z$ at the point of closest approach, and $\vec{p}$ denotes track momentum, and its angles are $\theta$ and $\phi$. A more realistic approach to find the PVs is adopted by clustering tracks using 4D Deterministic Annealing (DA) and timing information \cite{DA_1, cms_twiki_DA}. For this purpose, Eflow tracks are collected, and smearing of tracks is performed with impact parameter information and later time resolution (constant 25 ps in accordance with the arrival time resolution of minimum ionizing particles) \cite{Butler:2019rpu}. The implementation follows the MTD (MIP Timing Detector) sensitivity, the new subdetector being added to the CMS experiment as part of the High-Luminosity LHC (HL-LHC) upgrade that is going to improve the vertex resolution \cite{Solanki:2953961}. Prompt tracks are separated out using tight impact parameter requirements to ensure consistency with the interaction point and are used in the PV reconstruction. Specifically, these tracks are required to satisfy $p_T \geq 1$ GeV, $|\eta| < 3.0$, track significance, defined as the ratio between the impact parameter and its uncertainty $|d_0/\sigma(d0)| < 5$, keeping in mind the tracking efficiency drops for far values of impact parameters \cite{CMS:2020iwv}.  %and $|d_z/\sigma(dz)|$) $\geq 4$ respectively.

%The PVs are formed from the prompt tracks collection using 4D Deterministic Annealing method. The %Fig.~\ref{fig:vertex} shows the multiplicity of the PVs.  
%Jet flavor identification relies on the selection of b,c hadrons with tagging efficiencies parameterized as functions of $p_T$ and $\eta$. The implementation follows a sequential tagging strategy: subjets ordered by $p_T$ undergo b-tagging first, and those identified as b-jets are excluded from further processing. The remaining candidates then proceed through c-tagging, while all unflagged subjets receive the light-jet label. 

The study relies on substructure analysis of reconstructed large radius jets with radius R = 1.0, $p_T > 400$ GeV \& mass $\in$ [140, 200] GeV. From the pool of subjets with radius 0.3 originating from the large jets, the b- and c- jets are identified using b- and c- hadron association with efficiencies 70\% and 40 \% respectively together with mistagging probabilities parameterized as functions of $p_T$ \cite{ATLAS:2017bcq, ATLAS:2015prs}. The implementation follows a sequential tagging strategy i.e. subjets ordered by $p_T$ undergo b-tagging first, and those identified as b-jets are excluded from further processing. The remaining candidates then proceed through c-tagging, while all unflagged subjets receive the light-jet label.

%===========================================
\subsection{Inputs features}
We first consider a comprehensive set of jet substructure observables, following the strategy outlined in \cite{Chowdhury:2025mul}.  In addition to the standard substructure observables, we extend the input feature space with displacement-based information derived from the constituent Eflow tracks associated with the candidate top jet, which can enhance sensitivity to the flavor content and lifetime structure of the jet. In particular, long-lived b-hadrons produce SVs characterized by displaced tracks with sizable transverse and longitudinal impact parameters. Charm hadrons, owing to their intermediate lifetimes, give rise to moderately displaced tracks. In contrast, light-flavor jets originate predominantly from prompt fragmentation, resulting in impact parameter distributions that are small in magnitude and approximately symmetric about zero. This motivates us to construct variables discussed below.

\begin{figure}[htb!]
	\centering
	\includegraphics[scale=0.5]{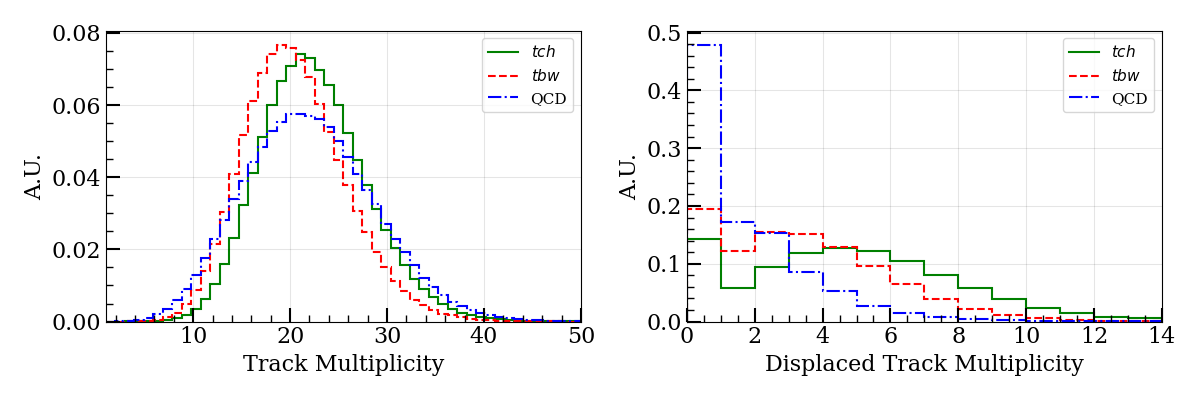}
	\caption{Track-level information within the reconstructed top fat jet for signal and background processes. The total number of associated tracks (left) and multiplicity of displaced tracks satisfying the impact parameter criteria described in the text (right).}
\label{fig:DT_1}
\end{figure}  

% DT variables ----------------------
The presence of additional heavy-flavor hadrons in the signal $tch$ in comparison to the backgrounds $tbw$ and QCD, results in a relatively large multiplicity of tracks within the reconstructed top jet. This enhancement is also evident in the distribution of the displaced tracks (DTs) as shown in Fig.~\ref{fig:DT_1}. All tracks associated with the top jet that do not meet the aforementioned prompt track selection criteria are classified as DT. The substantial multiplicity of DTs in the signal sample provides a strong handle for identifying heavy-flavor activity within the jet. %To capture this effect we can relay on the information from the tracking system which has a good sensitivity for mean proper decay length upto 10 cm. 
A few tagging variables are constructed out of the tracks from the top jet \cite{CMS:2021yhb}, which are sensitive to displacement viz, 

\begin{enumerate}[label={$-$}]
\item 2D transverse impact parameter significance, computed as the median logarithm (base 10) of jet track significance as defined above. As shown in the left plot of Fig.~\ref{fig:Dis_jet_1}, $\mathrm{IP^{2D}_{sig}}$ for prompt objects should peak near 0, while signals with more displaced tracks have higher values than the backgrounds.

\item Jet transverse angle, defined as median logarithm (base 10) of the angle between the displaced track direction and the vector connecting the innermost hit in the tracker to the PVs. The placeholder for the innermost tracker hit can be considered as the point of closest approach to the vertex in Delphes ($x_d, y_d, z_d$). The PV position is estimated from the average position of the tracks associated with the vertices, formed using smeared Eflow tracks input to the DA algorithm. The connecting vector of PV to DT hit is expected to be misaligned w.r.t the jet axis with large angles. The middle plot of Fig.~\ref{fig:Dis_jet_1} reflects this behaviour for signal with a significant attenuation in large $\theta_{\mathrm{2D}}$ values. 

\begin{figure}[htb!]
	\centering
	\includegraphics[scale=0.55]{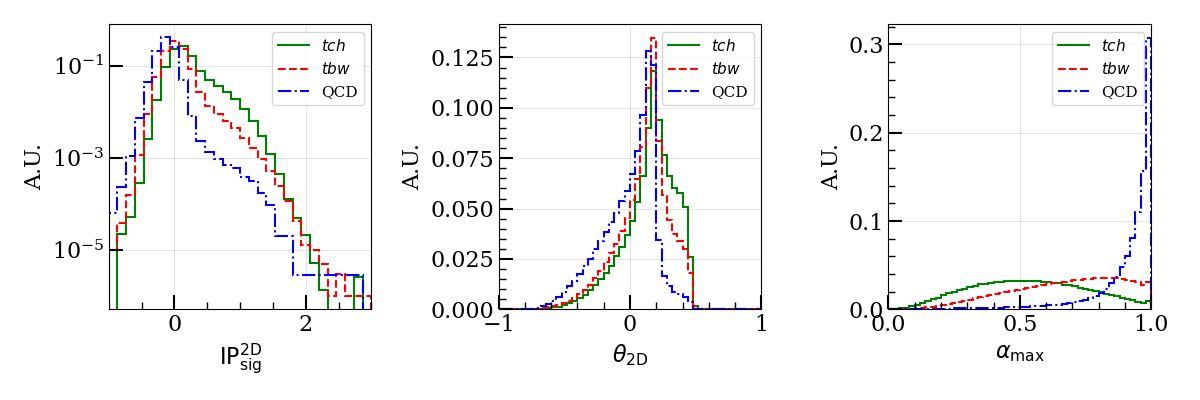}
	\caption{More track-based discriminators: $IP_{\mathrm{2D}}$ for all the track constituents of the top Jet (left), $\theta_{\mathrm{2D}}$ with top jet DTs (middle) and $\alpha_{max}$ (right) for signal and backgrounds.}
\label{fig:Dis_jet_1}
\end{figure}

\item Jet energy fraction to PV ($\alpha_{max}$) defined as, the maximum of the ratios of the track $p_T$s associated with the PVs in the top jet to all tracks of the top jet. Calculated as,

\begin{equation}
\alpha_{max}= max(\alpha\left(v_i\right))=max\left[\frac{\sum_{\text {tracks } \in v_i} p_{\mathrm{T}}^{\text {track }}}{\sum_{\text {all tracks }} p_{\mathrm{T}}^{\text {track }}}\right].
\end{equation}

Since a relatively larger amount of energy should be carried away by the DTs, which can form SVs, $\alpha_{max}$ with only PV tracks in the numerator makes the ratio smaller for the signal.      
\end{enumerate}

\begin{figure}[htb!]
	\centering
	\includegraphics[scale=0.55]{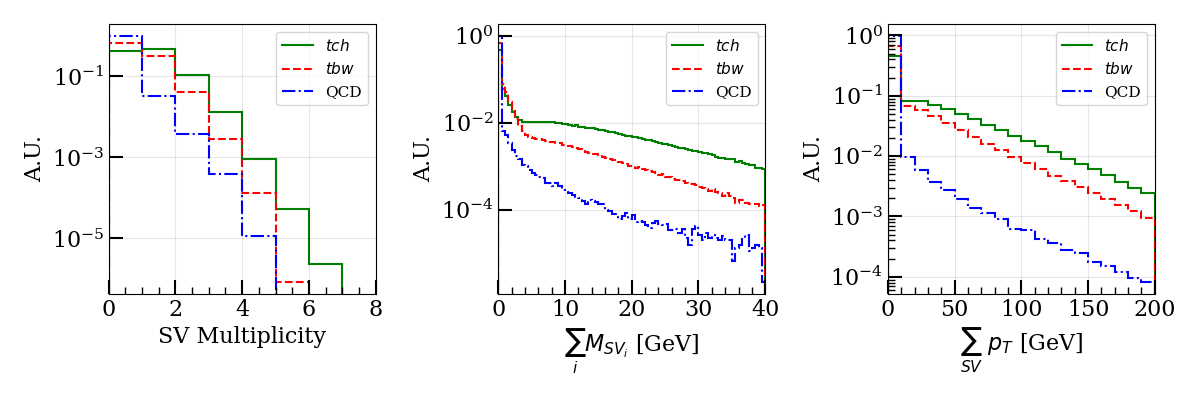}
	\caption{Secondary-vertex observables for candidate top jets: secondary vertex multiplicity (left), sum of invariant masses of reconstructed secondary vertices within the jet (middle), scalar sum of transverse momenta of tracks associated with these vertices (right).} 
\label{fig:SV}
\end{figure}

% SV -----------------------
The small but prevalent differences in signal and background in track-based analysis motivate a further exploration of SV information. To this end, we employ a simplified SV reconstruction strategy based on DTs associated with the top-jet constituents, where a SV is identified when at least two DTs satisfy proximity conditions with respect to their points of closest approach to the PV. Specifically, for any pair of tracks $i$ and $j$, a candidate SV is formed if their displacement coordinates fulfill
\begin{equation}
    |\Delta X_d^{ij}| < 1 \mathrm{~mm}, \quad |\Delta Y_d^{ij}| < 1 \mathrm{~mm}, \quad |\Delta Z_d^{ij}| < 1 \mathrm{~mm}.
\end{equation}
From the reconstructed SVs, we construct several SV-based observables that encode complementary information about heavy-flavor activity, plotted in Fig.~\ref{fig:SV}. These observables enhance discrimination power by explicitly incorporating lifetime information that is not fully captured by conventional jet substructure variables. These include: 
\begin{enumerate}[label={$-$}]
\item SV multiplicity $(N_{SV})$, reflecting the number of reconstructed displaced vertices within the jet;

\item sum of invariant masses of individual SVs $(\sum_i M_{SV_i})$, sensitive to the mass scale of heavy-flavor hadrons;

\item the scalar sum of transverse momenta of tracks associated with the SVs $(\sum_{SV_i} p_{T_i})$, probing the overall momentum carried by displaced decay products.
\end{enumerate}

To further enrich the feature space and probe the internal radiation structure of the candidate top jet, we extend our input set to include observables sensitive to energy-energy and energy-momentum correlations \cite{Chakraborty:2017mbz}. These variables characterize the distribution and angular correlations of energy deposits within the jet and are particularly effective in distinguishing boosted heavy-particle decays from QCD-induced jets. Their color structure and radiation pattern of a single jet can be probed as demonstrated in photon-jet studies \cite{Ellis:2012zp}. The additional inputs considered are summarized below. %(see Appendix~\ref{APP:energy_correlation} for distribution)}:
\begin{enumerate}[label={$-$}]
    \item  $\log_{10}(\tau_1)$: the logarithm of the 1-subjettiness variable, computed with one candidate axis. The N-subjettiness variable quantifies how well the jet radiation is aligned along $N$ axes, $\tau_1$ therefore measures the degree to which the jet exhibits a single-prong structure.
    
    \item Relative calorimeter energy fractions: $E_{ecal}/(E_{ecal} + E_{had})$, $E_{had}/ E_{ecal}$, represent the electromagnetic and hadronic energy content of the jet, respectively.
    
    \item Leading subjet energy fraction: $\lambda_J = \log(1 - \frac{p_{T_0}}{p_{T_J}})$,
    where $p{T_0}$ is the transverse momentum of the leading subjet and $p_{T_J}$ is that of the full jet.
    
    \item Subleading energy-energy correlation: $ECFJ = \frac{1}{E_J^2} \sum\limits_{i>j} E_i E_j$ ; for i,j = 2,3
    
    \item  Energy correlation functions (ECFs), denoted $ECF1, ECF2, ECF3$, defined as \begin{equation*}
        e_N=\sum_{i_1<i_2<\ldots<i_N \in J} z_{i_1} z_{i_2} \ldots z_{i_N}\prod_{b=1}^{N-1} \prod_{c=b+1}^N \Delta R_{i_b i_c}, ~\text{where}~ z_i \equiv \frac{p_{T_i}}{p_{T_J}}.
    \end{equation*} These observables capture multi-point correlations within the jet and are highly sensitive to multi-prong substructure. 
    
    \item Energy correlation ratios: $R2 = ECF3/ ECF2,~ C2= \frac{ECF3 ~*~ ECF1} {ECF2 ~*~ EFC2}$. These dimensionless combinations are designed to enhance discrimination between two- and three-prong topologies while reducing sensitivity to the overall energy scale.
\end{enumerate}
It is worth emphasizing that the utility of energy correlation functions and related observables becomes more potent for FCNC decay modes such as $t \to q \gamma, t \to q g$ where the final state involves a photon or a single parton recoiling against a jet. For completeness, Tab.~\ref{tab:inputs} lists the full set of 33 observables used in this analysis. The variables are grouped into three broad categories: Jet Substructure based variables, Displaced Track \& Secondary-Vertex observables and Energy Correlation parameters.

\begin{table}[htb!]
\centering
%\small
\begin{tabular}{>{\raggedright\arraybackslash}p{3.5cm}|>{\raggedright\arraybackslash}p{11cm}}
\toprule
\textbf{Category} & \textbf{Variables} \\
\midrule
\multirow{2}{*} {Jet Substructure} & $N_{sub-jets}$, $N_{b-jet}$, $N_{c-jet}$, $N_{L-jet}$, $p_T^{b-jet}$, $p_T^{c-jet}$, $\Delta E_T^{b-jet1}$, $\Delta E_T^{b-jet2}$, $\Delta E_T^{c-jet}$, $\tau_{21}^1$, $M_{b-jet1,b-jet2}$, $\tau_{32}^1$, $\Delta X_{c j}$, $\Delta X_{b j}$, $\Delta X_{c b}$\\
\midrule
Displaced Tracks &  $N_{trks}$, $N_{Dtrks}$, $\mathrm{IP^{2D}_{sig}}$, $\theta_{\mathrm{2D}}$, $\alpha_{max}$, $N_{SV}$, $\sum_i M_{SV_i}$, $\sum_{SV_i} p_{T_i}$\\
\midrule
Energy Correlation & $\log(\tau_1)$, $E_{ecal}/ E_{ecal} + E_{had}$, $E_{had}/ E_{ecal} + E_{had}$, $\lambda_{J}$, $ECFJ$, $ECF1$, $ECF2$, $ECF3$, $R2$, $C2$ \\
\bottomrule
\end{tabular}
\caption{Summary of the 33 input features used in the machine-learning analysis. The observables are grouped into jet substructure variables, displacement-sensitive track and secondary-vertex quantities and energy-correlation measures.}
\label{tab:inputs}
\end{table}

\begin{figure}[htb!]
	\centering
	\includegraphics[scale=0.35]{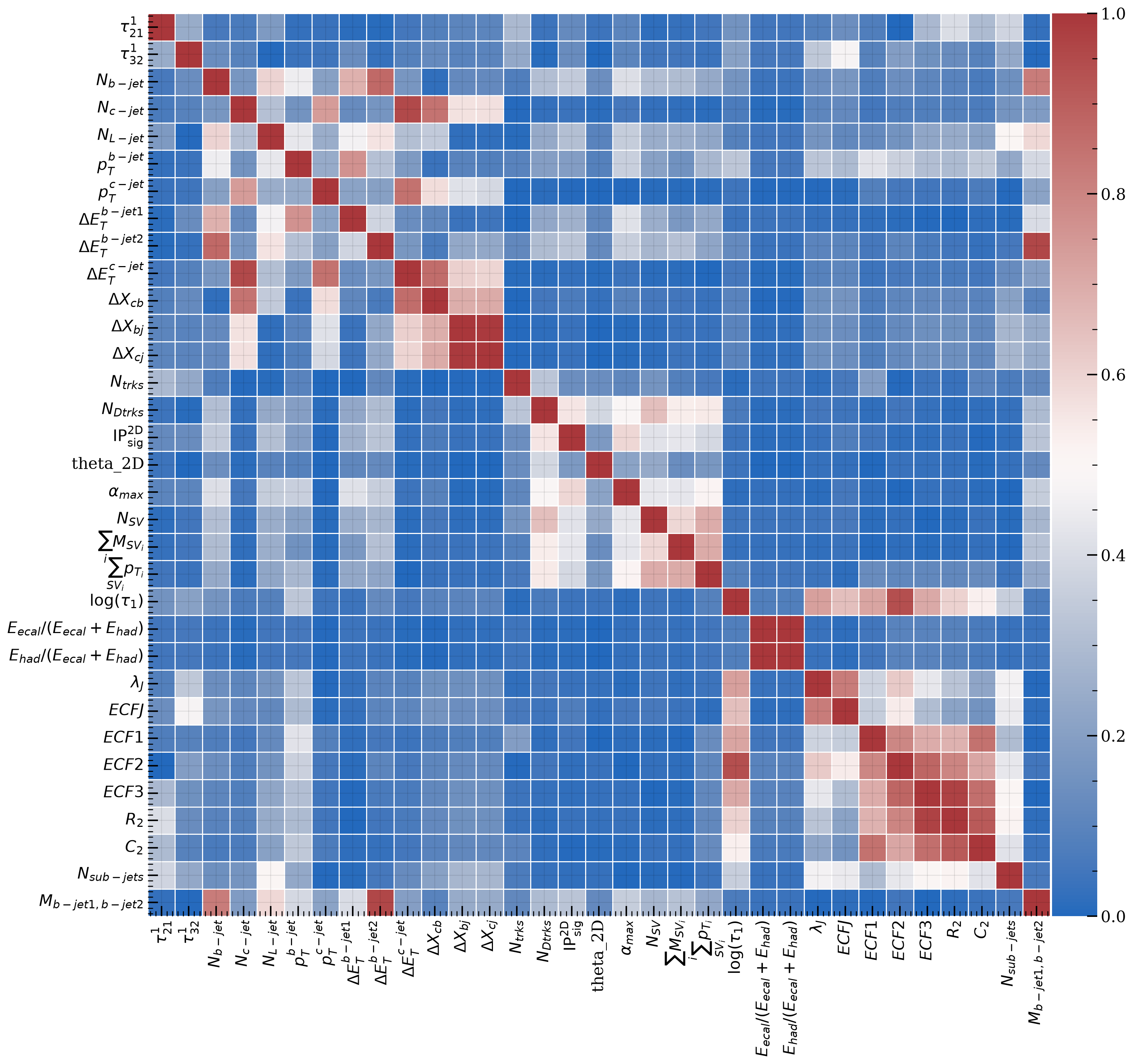}
	\caption{Correlation matrix of original input variables.}
\label{fig:IP_cor}
\end{figure}

This full set of input observables is utilized to examine the pairwise Pearson correlation matrix of the input features to identify redundancies that may adversely affect the learning procedure and may bias the interpretation of feature importance. The corresponding correlation matrix between feature pairs is shown in Fig.~\ref{fig:IP_cor} where an absolute correlation coefficient greater than 90\% are considered highly correlated which are $\Delta E_{T}^{c-jet} \leftrightarrow N_{c-jet} (0.95), \Delta E_{T}^{b-jet2} \leftrightarrow M_{b-jet1,b-jet2} (0.96), \Delta X_{cj} \leftrightarrow \Delta X_{bj} (0.99), ECF2 \leftrightarrow log(\tau_1) (0.94), ECF3 \leftrightarrow R2 (0.97)$, $ R2 \leftrightarrow C2 (0.911)$,  $E_{ecal}/ E_{ecal} + E_{had} \leftrightarrow E_{had}/ E_{ecal} + E_{had} (1.00)$. From each such pair, one representative variable, here the second one, is retained. Following the removal of highly correlated variables, we rank the remaining features using mutual information with respect to the class label. Mutual information \cite{PhysRevE.69.066138} quantifies the statistical dependence between an individual feature and the class label and is particularly effective in capturing nonlinear relationships. The scores are computed using the \textit{scikit-learn} implementation, and the features are ordered accordingly. The top 25 variables with the highest mutual information are then selected to define the reduced feature space used in the subsequent analysis which are summarized in Tab.~\ref{tab:inputs_final}.
\begin{table}[htb!]
\centering
%\small
\begin{tabular}{>{\centering\arraybackslash}p{\dimexpr\columnwidth}}
\toprule
\textbf{Variables}\\
\midrule
$N_{sub-jets}$, $N_{b-jet}$, $N_{c-jet}$, $N_{L-jet}$,  $M_{b-jet1,b-jet2}$, $\Delta E_T^{b-jet1}$, $p_T^{b-jet}$, $N_{SV}$, $N_{Dtrks}$, $\mathrm{IP^{2D}_{sig}}$,  $\sum_i M_{SV_i}$, $\tau_{32}^1$, $\sum_{SV_i} p_{T_i}$, $ECFJ$, $\theta_{\mathrm{2D}}$, $N_{trks}$, $\Delta X_{c b}$, $\lambda_{J}$, $\Delta X_{b j}$, $p_T^{c-jet}$, $\log(\tau_1)$, $\tau_{21}^1$, $\alpha_{max}$, $E_{ecal}/ E_{ecal} + E_{had}$, $R2$ \\
\bottomrule
\end{tabular}
\caption{Summary of the reduced input features used in the machine-learning analysis.}
\label{tab:inputs_final}
\end{table}

%Along with the trigger, we select a naive signal region (SR-III) with [$nSubjet ~\geq 3, nBjet \geq 1$], keeping in mind suitable choices of multiplicities of b and c tagged jets in ATLAS and CMS analyses.
Before discussing the details of the machine-learning architectures, we briefly comment on the trigger strategy adopted in this analysis. A simplified lepton-based trigger is employed with at least one isolated charged lepton (electron or muon) having $p_T > 150$ GeV, together with \met $>200$ GeV. This selection ensures efficient retention of signal-like events while suppressing purely hadronic QCD backgrounds, and reflects a realistic trigger configuration consistent with high-luminosity LHC conditions.

%===============================================
%\section{Description of models}
%\section{Machine Learning Models: t-SNE and UMAP}
\section{Unsupervised Embedding: t-SNE, UMAP and Feature Maps}
\label{sec:ml_model}
This section details the machine-learning models employed in the analysis, namely t-SNE and UMAP, which are non-linear dimensionality-reduction techniques used to embed the high-dimensional reconstructed observables into a low-dimensional space. The feature maps of the resulting embeddings are also briefly discussed.

\subsection{TSNE}
t-SNE \cite{vanderMaaten2008} is a nonlinear dimensionality-reduction technique designed to preserve local neighborhood structure when mapping high-dimensional data into a low-dimensional space. Given a set of high-dimensional input $\{x_i\}$, t-SNE constructs a probability distribution over pairs of points in the original space by converting pairwise distances $D(x_i,x_j)$ into conditional probabilities,
\begin{equation}
  p_{j|i} = \frac{\exp\!\left(-D(x_i,x_j)^2 / 2\boldsymbol{sigma}_i^2\right)}
  {\sum_{k \neq i} \exp\!\left(-D(x_i,x_k)^2 / 2\boldsymbol{\sigma}_i^2\right)},
\end{equation}
where $D$ is the Euclidean distance in the original formulation and $\boldsymbol{\sigma}_i$ is a point-wise bandwidth selected so that the Shannon entropy of the resulting distribution equals $\log_2(\text{perplexity})$. The perplexity hyperparameter controls the effective number of nearest neighbors considered for each point, interpolating between local structure (small perplexity) and broader global structure (large perplexity). The conditional probabilities are symmetrized into a joint distribution,
\begin{equation}
p_{ij} = \frac{p_{j|i} + p_{i|j}}{2N}.
\end{equation}
ensuring that every point contributes meaningfully to the objective regardless of the local density of its neighborhood.

In the low-dimensional embedding space $\{y_i\}$ pairwise similarities are modeled using a Student-$t$ distribution with one degree of freedom as,
\begin{equation}
q_{ij} = \frac{\left(1 + |y_i - y_j|^2\right)^{-1}}
{\sum_{k \neq l} \left(1 + |y_k - y_l|^2\right)^{-1}} .
\end{equation}
The heavy tail of the Student-$t$ kernel allows moderately distant points in $\{x_i\}$ to be placed further apart in the embedding without incurring a large penalty, thereby alleviating the \emph{crowding problem} \cite{vanderMaaten2008}.

The embedding coordinates $\{y_i\}$ are obtained by minimizing the Kullback-Leibler (KL) divergence between the high- and low-dimensional similarity distributions,
\begin{equation}
  \mathcal{L}_{\mathrm{t\text{-}SNE}}
    = \mathrm{KL}(P \| Q)
    = \sum_{i \neq j} p_{ij} \log \frac{p_{ij}}{q_{ij}}.
\label{eq:tsne_loss}
\end{equation}
This quantity serves as the loss function optimized during gradient descent because it naturally encourages preservation of local structure. In particular, when a pair with large $p_{ij}$ is represented by a small $q_{ij}$, the penalty becomes large; however, if both $p_{ij}$ and $q_{ij}$ are small, the loss is modest.

Standard t-SNE is non-parametric, i.e. the low dimensional representation is defined only for the training dataset and does not provide an explicit mapping function for unseen samples. Parametric t-SNE~\cite{vanderMaaten2009} overcomes
this by training a neural network to learn the mapping by minimizing the same KL-divergence objective.  

\begin{figure}[htb!]
\centering
\begin{tikzpicture}[
    node distance=12mm and 10mm,
    box/.style={draw, rounded corners, thick, align=center, minimum height=1cm, minimum width=3.0cm},
    arrow/.style={->, thick}
]
\node[box] (pca) {PCA preprocessing};
\node[box, right=of pca] (aff) {Multiscale affinity\\computation};
\node[box, right=of aff] (init) {Low-dimensional\\initialization};
\node[box, right=of init] (ee) {Early exaggeration};
\node[box, below=of ee] (kl) {KL divergence\\minimization};

\draw[arrow] (pca) -- (aff);
\draw[arrow] (aff) -- (init);
\draw[arrow] (init) -- (ee);
\draw[arrow] (ee) -- (kl);
\end{tikzpicture}
\caption{OpenTSNE pipeline.}
\label{fig:tsne_pipeline}
\end{figure}
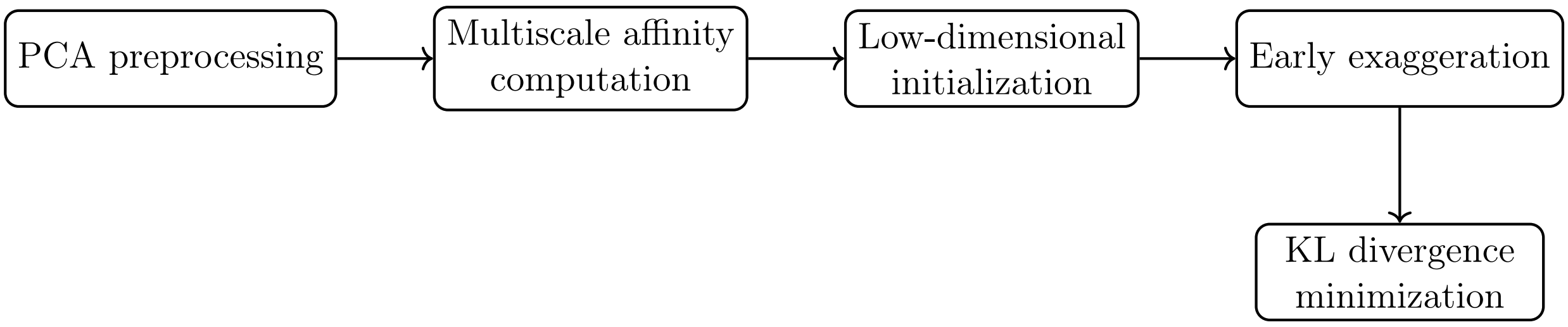

In the present work, we use the out-of-sample extension implemented in \textsc{OpenTSNE} ~\cite{Policar2024}, which provides efficient approximate nearest-neighbor search and supports multiscale affinity construction. The embedding is fitted on the training sample and the test sample is projected onto it. To improve joint preservation of local and global manifold structure, the single-perplexity affinity is replaced by a multiscale scheme that combines affinities computed at perplexity values of 3, 5, and 8. Prior to embedding, the input features are projected onto their principal components via PCA, both to suppress noise dimensions and to provide a globally consistent initialization that reduces fragmentation and accelerates convergence. In high-dimensional feature spaces where Euclidean distances become less discriminative, cosine distance is used as the neighborhood metric to define more meaningful affinities. The full pipeline is summarized in Fig.~\ref{fig:tsne_pipeline}.

\begin{figure}[htb!]
    \centering
    \includegraphics[width=1.0\linewidth]{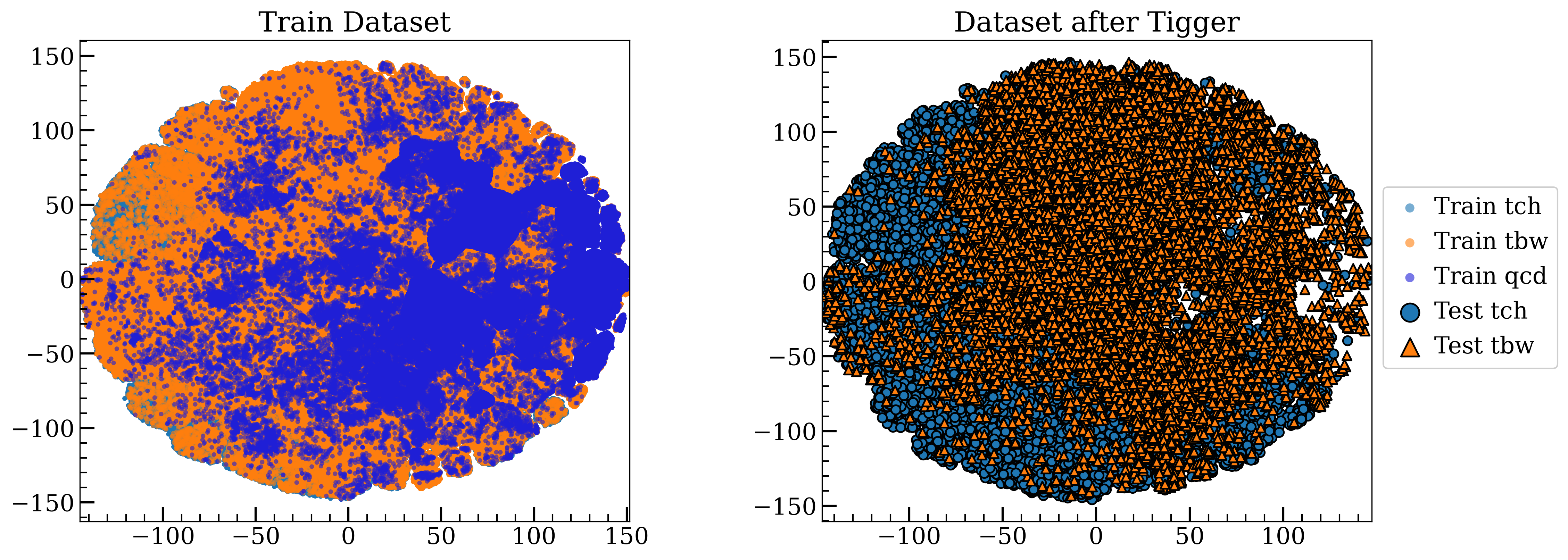}
    \caption{2D visualisation of t-SNE output for $tch$, $tbw$ and QCD samples before (Left) and after trigger (Right) selection. The comparison illustrates the change in the event distribution and class composition in the learned non-linear embedding. $tch$ events are preferentially concentrated toward the left, QCD on the right region, while the $tbw$ events populate a broader region extending across the central and upper region of the space.}
    \label{fig:2d_op_tsne}
\end{figure}

Fig.~\ref{fig:2d_op_tsne}, displays the two-dimensional t-SNE embedding of the train dataset before and test dataset after the trigger selection. The 2D space exhibits a clearer structure, with $tch$ events clustering predominantly in the left and lower regions, while $tbw$ events occupy a broader, more diffuse region extending toward the center and right. This spatial reorganization reflects the enhanced discriminating power of the selected features in the reduced phase space which motivates us to use this space to draw inferences for signal-region selection. It should be noted that, since t-SNE preserves neighborhoods rather than distances, the axes and the relative distances between clusters should be interpreted qualitatively.\footnote{It is worth noting that the loss function Eq.~\ref{eq:tsne_loss} is non-convex, so different starting points can produce different embeddings.}

\subsection{UMAP}
UMAP \cite{McInnes2018} is an another manifold-learning technique grounded in Riemannian geometry and topological data analysis. Rather than working with probability distributions, it assumes that the data lie on a locally connected manifold and constructs a weighted $k$-nearest-neighbor graph. The directed edge weight between points $x_i$ and $x_j$ is given by,
\begin{equation}
v_{j|i} = \exp\!\left(-\frac{d(x_i, x_j) - \rho_i}{\Sigma_i}\right),
\end{equation}
where $d$ is the cosine distance, $\rho_i$ is the distance to the nearest neighbor of $x_i$ which ensures local connectivity, and $\Sigma_i$ is a normalization determined by \texttt{n\_neighbors} (analogous to the role of perplexity in t-SNE). The directed weights are symmetrized via the probabilistic union,
\begin{equation}
p_{ij} = v_{j|i} + v_{i|j} - v_{j|i}\, v_{i|j}.
\end{equation}

In the low-dimensional space $\{y_i\}$, pairwise similarities are modeled by a differentiable curve
\begin{equation}
q_{ij} = \frac{1}{1 + a|y_i - y_j|^{2b}},
\end{equation}
where $a$ and $b$ are hyperparameters determined by the chosen \texttt{min\_dist}. The embedding is obtained by minimizing the binary cross-entropy objective between the two representations called fuzzy simplicial sets:
\begin{equation}
\mathcal{L}_{\mathrm{UMAP}} =
\sum_{i \neq j}
\left[
p_{ij} \log \frac{p_{ij}}{q_{ij}} +
(1 - p_{ij}) \log \frac{1 - p_{ij}}{1 - q_{ij}}
\right].
\end{equation}
where the first term is attractive, penalizing separation of nearby neighbors, and the second is repulsive, preventing collapse of distant points. Compared to the KL divergence in t-SNE, this symmetric objective better preserves global inter-cluster structure alongside local fidelity.

\begin{figure}[htb!]
    \centering
    \includegraphics[width=1.0\linewidth]{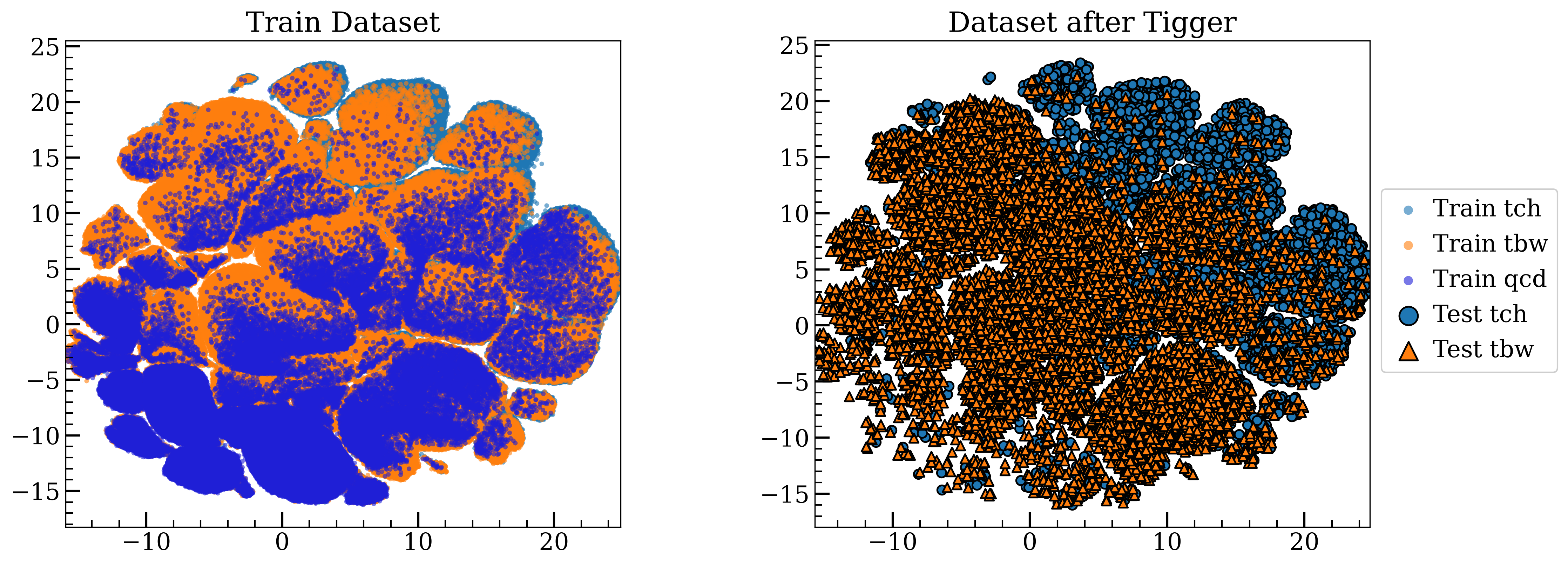}
    \caption{Similar 2D manifold visualization of UMAP embedding as t-sne Fig.~\ref{fig:2d_op_tsne} for before (Left) and after (Right) trigger selection. $tch$, $tbW$ and QCD events occupy predominantly top right, central and bottom left regions respectively in the space. The orientation of the layout is arbitrary, so region labels apply to this figure only.}
    \label{fig:2d_op_umap}
\end{figure}

In the present work, UMAP is configured with \texttt{n\_neighbors}~$= 8$, \texttt{min\_dist}~$= 0.8$, cosine distance as the neighborhood metric, and initialized using PCA projections of the input features, trained for 300 epochs. Fig.~\ref{fig:2d_op_umap} shows the 2D UMAP projection as shown for t-SNE but the different classes in the UMAP embedding is occupying regions different than t-SNE. These regions should be interpreted only within each figure, and the two embeddings should not be compared by position. 

%\subsection{PACMAP}

% \begin{figure}[htb!]
%     \centering
%     \includegraphics[width=0.49\linewidth]{figure/pacmap_op_1.png}
%     \includegraphics[width=0.49\linewidth]{figure/pacmap_op_2.png}
%     \caption{2D visualisation of the output of PACMAP.}
%     \label{fig:2d_op_pacmap}
% \end{figure} 

% \subsection{CBMAP}

% \begin{figure}[htb!]
%     \centering
%     \includegraphics[width=0.49\linewidth]{figure/cbmap_op_1.png}
%     \includegraphics[width=0.49\linewidth]{figure/cbmap_op_2.png}
%     \caption{2D visualisation of the output of CBMAP.}
%     \label{fig:2d_op_cbmap}
% \end{figure} 

%\subsection{Physics-guided bottleneck autoencoder}

\subsection {Feature engineering}
\label{sec:feature_engineering}
\begin{figure}[htb!]
    \centering
    \includegraphics[width=0.49\linewidth]{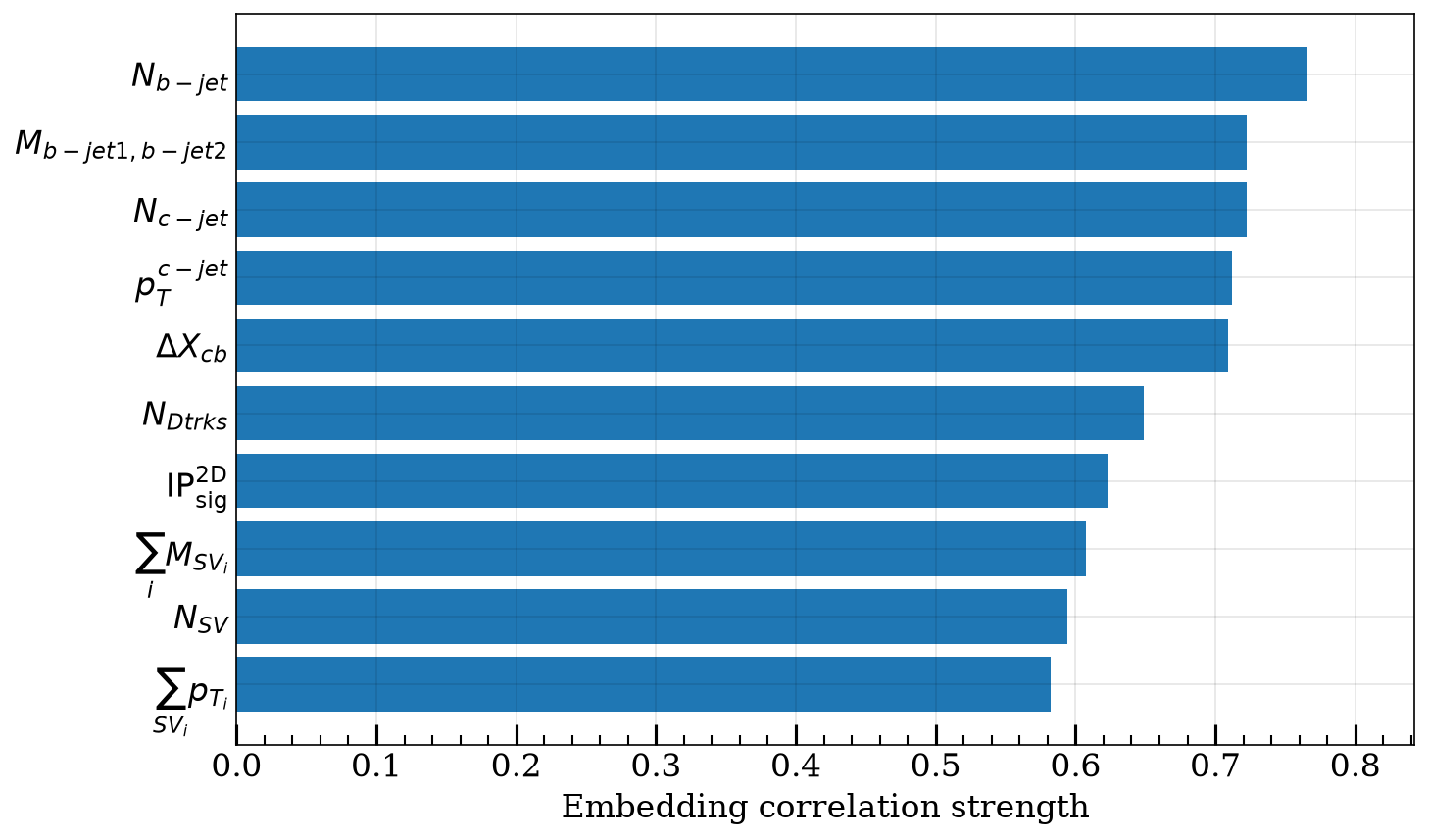}
    \caption{Ranking of first 10 input variables according to their combined Spearman correlation with the two coordinates of the t-SNE representation.}
    \label{fig:feature_imp}
\end{figure}

The geometric separation of events in the 2D representations of t-SNE and UMAP is driven primarily by a subset of input features, which can be identified by directly measuring their correlation with the resulting event topology. One way to quantify this relationship is through the Spearman rank correlation, which can capture the nonlinear monotonic relationships between each input variable and the embedding coordinates $z_1$ and $z_2$, combined into an importance score,      
\begin{equation}
I_j = \sqrt{\rho(x_j, z_1)^2 + \rho(x_j, z_2)^2},
\end{equation}
where $\rho$ denotes the Spearman correlation coefficient. Higher scores of $I_j$ indicate that a given feature strongly governs event separation in the embedding space. The resulting ranking is shown in Fig.~\ref{fig:feature_imp}.
The ranking reveals that heavy-flavor jet topology observables, namely $N_{b-jet}$, $M_{b-jet1,b-jet2}$, $N_{c-jet}$, $\Delta X_{cb}$, $N_{SV}$ etc., exhibit the strongest correlations. This is expected since the signal $tch$ is characterized by enhanced b-jet multiplicities and a resonant $b\bar{b}$ invariant mass near the Higgs mass, which are absent in the QCD and $tbW$ backgrounds. Note that this is not the feature importance in the supervised classification sense but a measure of association since $I_j$ depends on the orientation of the map.

\begin{figure}[htb!]
    \centering
    \includegraphics[width=1.0\linewidth]{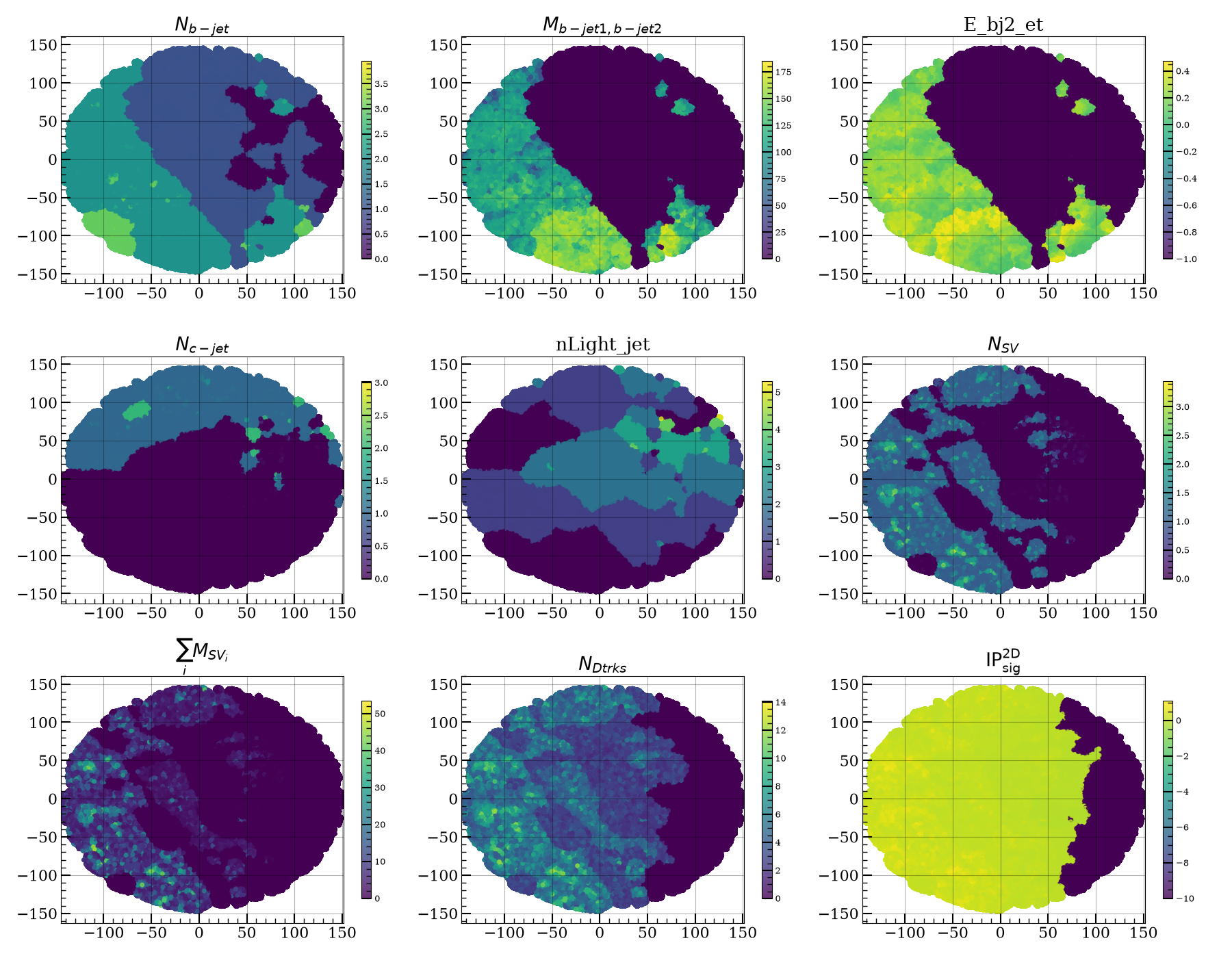}
    \caption{Feature maps of a few influential variables projected onto the t-SNE embedding space. The color scale represents locally smoothed feature values obtained through KNN regression.}
    \label{fig:feature_cor}
\end{figure}

To visualize how the most influential input variables are distributed over the learned representation, we project a subset of the dominant features onto the 2D embedding of t-SNE, as shown in Fig.~\ref{fig:feature_cor}. For each feature \texttt{KNeighborsRegressor} with $k=40$ is used, which interpolates feature values across the embedding using continuous gradients $(\partial x_j/\partial z_1,\, \partial x_j/\partial z_2)$ and thus facilitating spatial correlations between the learned manifold and the underlying physical observables to be visualized. In contrast to the Spearman method which measures global association between the features and the embedding space, the \texttt(KNN) method is sensitive to local structure and non-linear variations. The dominant variables exhibit clear spatial gradients. In particular, the signal-enriched region on the left-hand side is characterized by enhanced $b$-jet multiplicity and values of $M_{b\bar b}$ concentrated around the Higgs-boson mass. The heavy-flavour jet multiplicities, together with displaced-vertex and track-based observables, also display coherent spatial patterns, indicating that the embedding retains information from both the hard-scattering kinematics and the displaced-signature observables relevant to the signal.
The emergence of localized regions with distinct combinations of kinematic, flavour, and displaced-signature observables suggests that the manifold contains physically interpretable substructures. This provides motivation for performing an explicit clustering of the embedding space, as discussed in the following section.

%%%%%%%%%%%%%%%%%%%%%%%%%%%%%%%%%%%%%%%%%%%%%%%%%%%%%%%%%%%%%%%%%%%
\section{Results and future projections}
\label{sec:results}
Besides visualization, the 2D embeddings of t-SNE/UMAP offer several complementary avenues for interpretation: 
\begin{itemize}
    \item The embedding coordinates can be used directly as input features to a supervised classifier, exploiting the geometric separation of signal and background in the learned manifold. Classification in a reference embedding
    has been demonstrated for single-cell data~\cite{Policar2021}.
    
    \item Density-based (DBSCAN~\cite{Ester1996}, HDBSCAN~\cite{McInnes2017}) or centroid-based (K-means)~\cite{k-means} clustering algorithms can be applied to the embedding to identify coherent regions, each characterizable in terms of original physical observables. This work \cite{Linderman2019b} has already shown that t-SNE is able to recover well-separated clusters. 
    
    \item Localized regions and classifier decision boundaries in analysis-specific space can provide a basis for defining signal- and control-enriched regions. In this approach, anomalous event densities or deviations from a background model could be investigated. Related approaches have been demonstrated by ATLAS using weakly supervised classification \cite{ATLAS:2020iwa} and unsupervised anomaly detection \cite{ATLAS:2023ixc}.  
    
    %\tcr{Remove? UMAP also supports a parametric formulation in which a neural network learns the embedding function, allowing scalable training and straightforward out-of-sample transformations. This parametric variant is particularly well suited for integration with autoencoder-style architectures \cite{Sainburg2020ParametricUE}}.
    
%    {\textcolor{red}{AC: Can it be done with Real data? If yes, how!}} \tcb{Data driven is probably a strong phrase here. I have updated this part; see this article https://www.atlas.cern/updates/briefing/search-new-particles-machine-learning}
\end{itemize}
In the following, we discuss two methodologies - classifier-based and cluster-based strategies for the analysis. Ideally both the methods should provide similar results, however, we find classifier-based one provides a better sensitivity on the BSM physics.

\subsection{Method I: Classifier analysis with embedded dimensions}
Manifold-learning techniques have increasingly been explored in collider analyses, particularly in anomaly detection and jet substructure studies~\cite{Farina:2018fyg,Collins:2021nxn}, where learned latent representations are subsequently used for classification or region-of-interest identification. Here, the embeddings $y_i \in \mathbb{R}^2$ obtained from t-SNE and UMAP are used as input features to a supervised classifier $g_{\phi}(y)$, motivated by the expectation that if signal and background populate distinct regions of the low-dimensional manifold, the compressed embedding retains the most relevant discriminating information while filtering noise and redundant correlations present in the original space $x_i \in \mathbb{R}^D$:
\begin{equation}
x \xrightarrow{f_\theta} y \in \mathbb{R}^2 \xrightarrow{g_\phi} \hat{y}_{\text{label}}.
\end{equation}
Since the embedding is learned without label information, any separation in the reduced space reflects geometric structure intrinsic to the data rather than label-driven optimization, making this approach particularly attractive for BSM searches where fully supervised training may introduce model dependence.

We employ Light Gradient Boosting Machine (LightGBM)~\cite{lgm2017} specialized in fast, efficient, and scalable decision tree-based gradient boosting for large-scale data\footnote{LightGBM offers superior computational efficiency over XGBoost through its histogram-based learning algorithm and leaf-wise tree growth strategy.} trained on the embedding coordinates of signal and background events passing the trigger selection. The classifier performance is benchmarked across embeddings using an 80--20\% train-test split with weighted training. Each event is assigned a weight proportional to $\sigma_i{\cal L}/N_i$ where $\sigma_i$ is the sample cross section, $N_i$ is the number of generated events, and $\cal{L}$ being the integrated luminosity. After the train--test split, the total weighted yields of the signal and background samples in the training set are calculated and the training weights are rescaled such that the total weighted signal and background contributions are equal to avoid any bias in classifier optimization. This balancing is applied only during classifier training and does not alter the physical normalization of the samples, keeping the test sample independent. LightGBM is configured with 200 estimators, a learning rate of $0.1$, maximum tree depth of 6, 31 leaves per tree, minimum 50 samples per leaf, and a column subsampling ratio of $0.8$, with all other parameters set to their defaults. 
%\tcb{The XGBoost result on the full input feature set from our previous work \cite{Chowdhury:2023jof} (Fig.~7 therein).

\begin{figure}[htb!]
    \centering
    \includegraphics[width=0.49\linewidth]{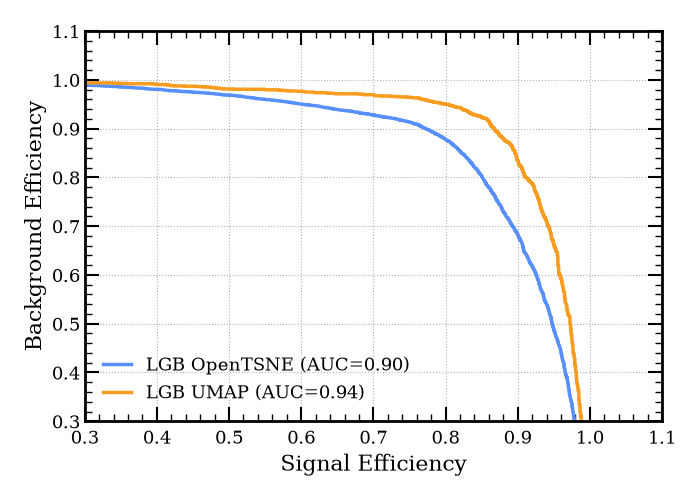}
    \includegraphics[width=0.49\linewidth]{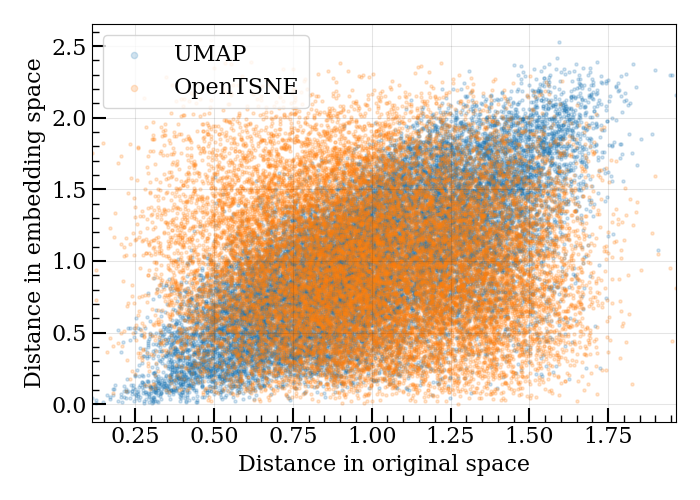}
    \caption{Left: ROC curves for signal vs.\ background from LightGBM trained on the 2D embedding coordinates of t-SNE and UMAP. Right: Pairwise distance correlation scatter plot between the original high-dimensional feature space and the corresponding two-dimensional embeddings. Randomly sampled event pairs from signal and background are used to compute Euclidean distances in both spaces of t-SNE and UMAP.}
    \label{fig:roc}
\end{figure}

The ROC curves in left panel of Fig.~\ref{fig:roc} show that signal-background differences are well encoded in the two-dimensional embeddings despite the large dimensionality reduction. The AUC obtained are $0.9$ and $0.94$ for OpenTSNE and UMAP, with the improvement in UMAP from t-SNE particularly pronounced in the high signal-efficiency regime. A plausible reason for the improved result in UMAP can be attributed to the fact that UMAP preserves a stronger relationship between the original high-dimensional space and the 2D embedding than t-SNE. In this regard, we compute pairwise distance correlations, both Pearson and Spearman, between the Euclidean distances of point pairs in the original and embedded spaces. The Pearson coefficient quantifies the extent to which the embedding preserves distances linearly, while the Spearman coefficient assesses whether the relative ordering of distances, i.e. the local neighborhood structure, is preserved. The Pearson correlation increases from $0.606$ for t-SNE to $0.663$ for UMAP, while the corresponding Spearman correlation increases from $0.593$ to $0.648$. Thus, UMAP exhibits a stronger linear as well as monotonic correspondence with the original feature space than t-SNE, a trend also reflected in the distance-correlation study shown in the right panel of Fig.~\ref{fig:roc}. We stress, however, that this correlation alone does not establish a causal relationship between geometric preservation and classification performance, but provides an indication that the UMAP embedding retains more of the structure relevant to the original feature space.

\subsection{Method II: Cluster analysis}
\begin{figure}[htb!]
    \centering
    \includegraphics[width=0.49\linewidth]{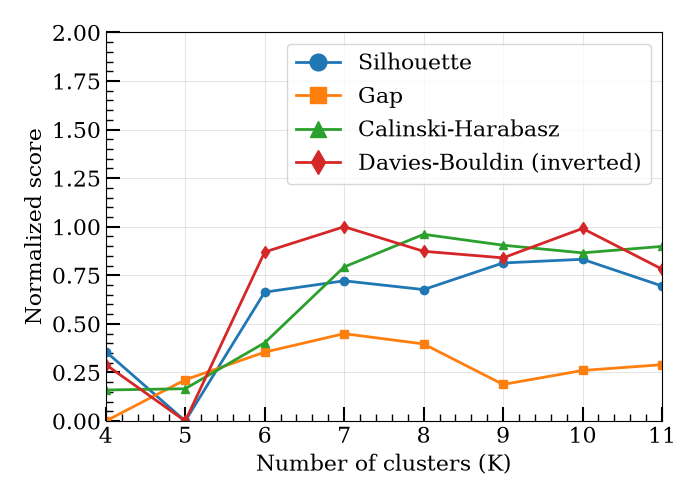}
    \includegraphics[width=0.49\linewidth]{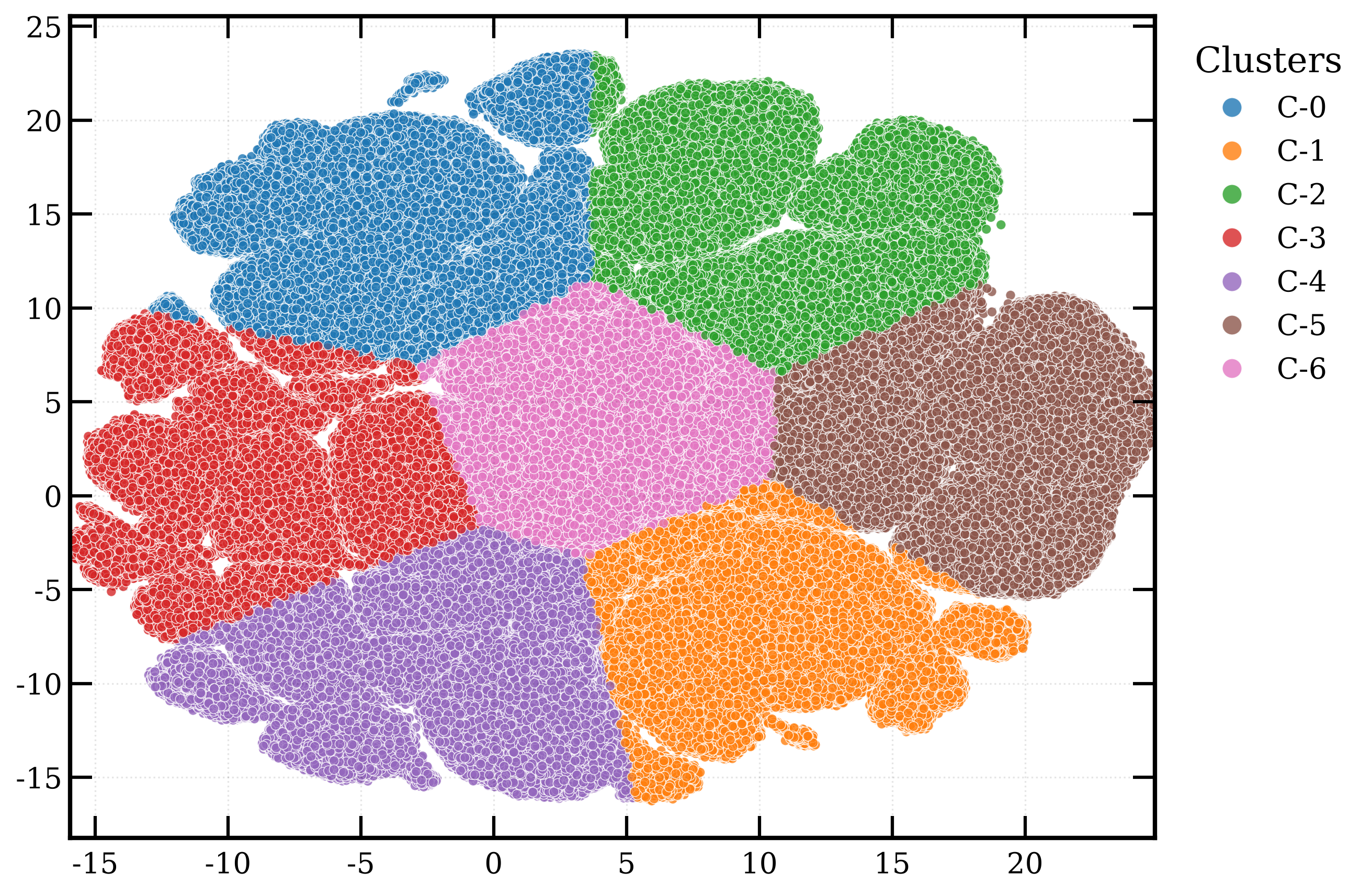}
    \caption{ Left: Normalized score versus the number of clusters ($k$) obtained from K-means clustering of the embedding, indicating the optimal cluster number for different metric. Right: K-means clustering of the 2D manifold of UMAP. Events are grouped into 7 clusters, illustrating how the manifold organizes signal and background processes into distinct regions of the embedding space.}
    \label{fig:clusters}
\end{figure}

\begin{figure}[htb!]
    \centering
    \includegraphics[width=\linewidth]{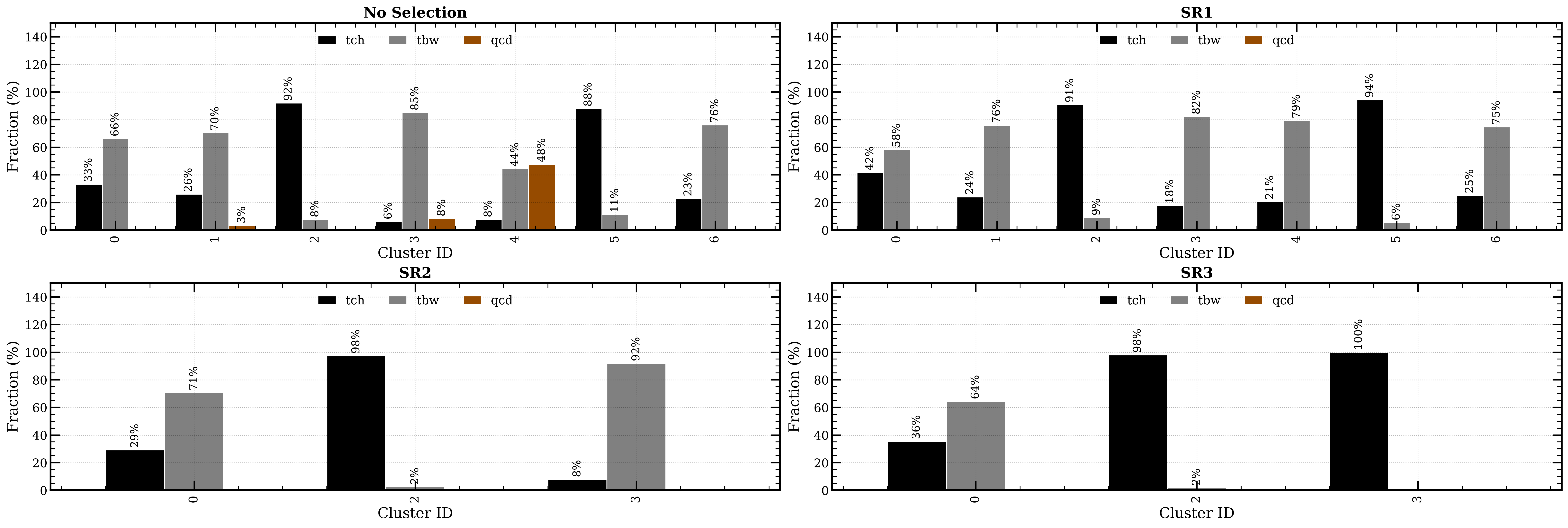}
    \caption{Cluster composition in top left corresponds to no selection; top right denotes SR-I selection, bottom left is SR-II selection, bottom right indicates SR-III selection.
    It is defined as the number of events of a given process in a cluster divided by the total number of events in that cluster, so the fractions of all processes sum to 100\% in each cluster.}
    \label{fig:clusters_comp}
\end{figure}

Another way to investigate the structure of the learned embedding is by identifying regions corresponding to distinct physical processes and performing an unsupervised clustering of the space. As a first step, the number of clusters is investigated using K-means clustering \cite{k-means} with the $k$-means++ \cite{Arthur2007} initialization. To determine a suitable number of clusters, we evaluate several complementary clustering diagnostics, including the silhouette score \cite{Rousseeuw1987}, Calinski--Harabasz (CH) index \cite{Calinski1974}, Davies--Bouldin (DB) index \cite{Davies1979} (inverted), and the gap statistic \cite{Tibshirani2001}. Fig.~\ref{fig:clusters} shows the normalized values of these clustering metrics as a function of the number of clusters. All these methods exhibit broadly consistent behavior and favor a clustering with $\sim 7-8$ clusters. We therefore adopt $K=7$ as a representative choice for the subsequent analysis. The resulting clusters partition the embedding into several well-defined regions shown in the right plot of Fig.~\ref{fig:clusters}, where each event in it is colored according to its assigned cluster label. The stability of the cluster is checked under resampling of events and the agreement between them is measured by Adjusted Rand Index (ARI)~\cite{Hubert1985} (mean value of ARI $\sim 0.98$) which reflects the consistency of the clusters under slightly different conditions. To understand the physical content of these clusters, we compute the class composition within each cluster by evaluating the fraction of signal and background events contained in each cluster, as illustrated in Fig.~\ref{fig:clusters_comp} for different choices of selection. Clustering without any selection, denoted in the top left plot, infers the embedding organizes the dataset into several well-defined regions, most of which correspond to distinct event topologies to a large extent. Such as clusters with ID 2,5 are strongly enriched in the FCNC signal $tch$, while others like clusters 3, 4 have QCD multijet events, and clusters 0, 1, 3, 6 are dominated by $tbW$ background events.
 
\begin{figure}[htb!]
	\centering
	\includegraphics[scale=0.25]{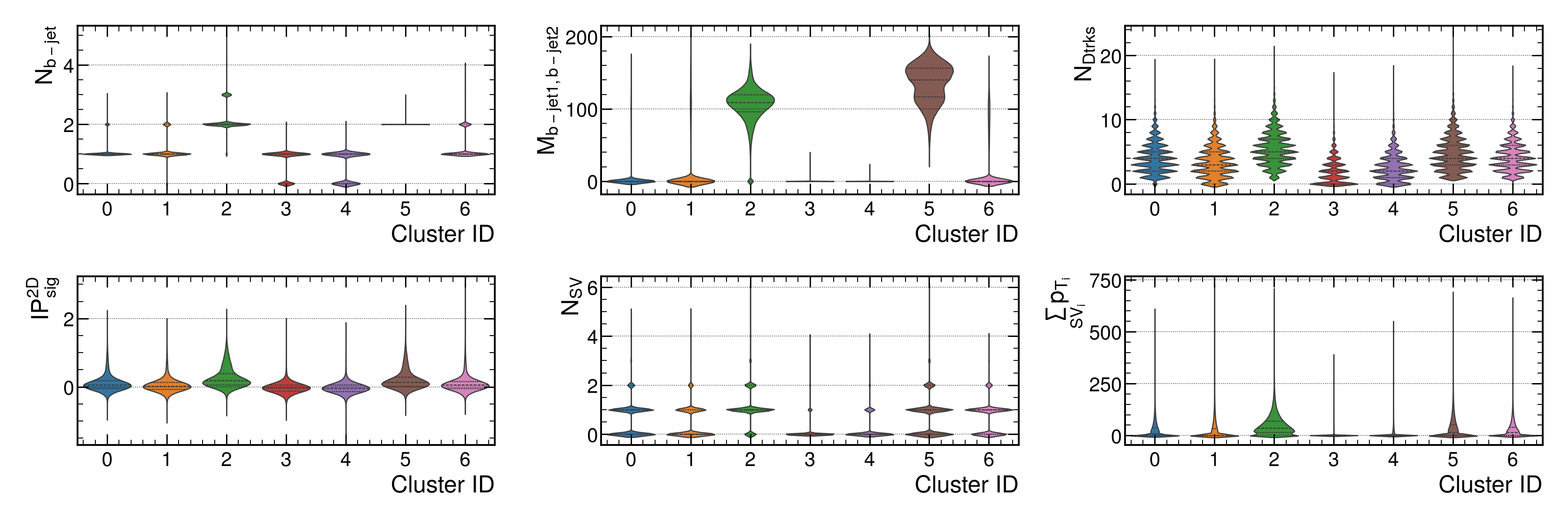}
	\caption{Variation of a few important discriminators across 7 clusters. }
\label{fig:feat_var_cluster}
\end{figure}

The signal-enriched clusters emerge naturally in the regions of the embedding that exhibit the characteristic heavy-flavor features identified in the feature-gradient analysis of Fig.~\ref{fig:feature_cor} and, in turn, Fig.~\ref{fig:2d_op_umap} for UMAP. Notice location of the signal in both the t-SNE and UMAP embedding are different. The feature analysis in Sec.~\ref{sec:feature_engineering} provides a physics-motivated basis for defining dedicated signal regions from the observables that exhibit strong gradients over the manifold. We check the variation of these features across the clusters, which can further help with the choice of signal-enriched regions. This is demonstrated in Fig.~\ref{fig:feat_var_cluster} for the events survived after a baseline selection of  $N_{Lep} \geq 1$, $p_T^{Lep} > 50$ GeV, \met $>$ 100 GeV. In particular, the signal-like clusters viz. 2,5 show high density of events around the region: $N_{b-jet} \geq 1$, $M_{b-jet1,b-jet2} \sim 130$ GeV, $N_{SV} \sim 2$, $N_{Dtrks} \simeq 3-4$, $\sum_{SV_i}p_{T_i} \sim 50$ GeV, etc. These observables are therefore used to construct complementary signal regions targeting different characteristics of the FCNC signal.

%\subsection{Feature distribution in clusters}

Based on the above discussion, we define three signal regions building on the baseline selection, as summarized in Tab.~\ref{tab:SR} and discussed below.

\begin{enumerate}
    \item SR-I targets events containing displaced-vertex and track signatures information with phase space requiring at least one SV with minimum mass of $1$ GeV and minimum scalar $p_T$ sum of SV tracks of 30 GeV along with the baseline selection. The top-jet candidate must contain at least $15$ tracks, of which at least $3$ are displaced, and the mean logarithm of the transverse impact-parameter significance of its tracks must not exceed $0.5$. This methodology does not include any observables that involve standard b-tagging technique.

    %\item SR-II is designed with a complementary approach of identifying pronounced heavy-flavor tagging methodology, requiring at least 3 subjets, with minimum two $b$-jets, together with an invariant mass consistent with the Higgs-boson decay to $b\bar b$.

    %\item  SR-III provides a less restrictive heavy-flavor selection based primarily on the presence of multiple subjets among which at least 1 is tagged as $b$-jet and 1 is $c$-jet, thereby retaining a broader region of phase space. 
    \item SR-II is designed with a complementary approach of identifying pronounced heavy-flavor tagging methodology, requiring at least 3 subjets, among which at least 1 is tagged as $b$-jet and 1 is $c$-jet. No displaced-vertex or track-multiplicity information is used, so SR-II is independent of SV reconstruction.
    
    \item Finally, we define SR-III, a signal region that extends the SR-II with displaced-activity requirements. Events must satisfy all SR-II criteria and additionally contain at least one SV and at least $10$ tracks inside the top jet which helps in suppressing the background further.
\end{enumerate}

\begin{table}[htb!]
\centering
\begin{tabular}{>{\raggedright\arraybackslash}p{2cm}|>{\raggedright\arraybackslash}p{14cm}}
\toprule
\textbf{Region} & \textbf{Selection Criteria} \\
\midrule
%Trigger & $N_{Lep} \geq 1$, $p_T^{Lep} > 150$ GeV, \met $>$ 200 GeV \\
%\midrule
SR-I & $N_{Lep} \geq 1$, $p_T^{Lep} > 50$ GeV, \met $>$ 100 GeV, $N_{DV} \geq 1$, $\text{IP}_{sig}^{2D} \leq 0.5$, $\sum_{SV_i}p_{T_i} > 20$ GeV, $N_{trks} \geq 10$, $N_{Dtrks} \geq 3$, $\sum_{i}M_{SV_i} >1$ GeV\\
%\midrule
%SR-II & $N_{Lep} \geq 1$, $p_T^{Lep} > 50$ GeV, \met $>$ 100 GeV, $N_{Subjet} \geq 3$, $N_{b-jet} \geq 2$, $M_{bb} = [100,160]$ GeV \\
\midrule
SR-II & $N_{Lep} \geq 1$, $p_T^{Lep} > 50$ GeV, \met $>$ 100 GeV, $N_{Subjet} \geq 3$,  $N_{b-jet} \geq 1$, $N_{c-jet} \geq 1$\\
\midrule
SR-III & $N_{Lep} \geq 1$, $p_T^{Lep} > 50$ GeV, \met $>$ 100 GeV, $N_{Subjet} \geq 3$, $N_{b-jet} \geq 1$,$N_{c-jet} \geq 1$, $N_{DV} \geq 1$, $N_{trks} \geq 10$, \\
\bottomrule
\end{tabular}
\caption{Signal regions used in this analysis.}
\label{tab:SR}
\end{table}

%As discussed previously the clusters which are located on the right side of the embedding regions where the observables exhibit strong gradients tend to be populated predominantly by signal events. In contrast, clusters dominated by background processes correspond to regions where the heavy-flavor observables are less pronounced. For example, QCD multijet events typically populate the south-east direction of the manifold, characterised by lower $b\bar{b}$ invariant masses and large light-jet multiplicity, whereas $tbW$ events primarily populate clusters 1 and 2. The clustering analysis, therefore, confirms that the embedding not only separates events geometrically but also organises them according to physically meaningful features of the underlying processes.

The trade-off between background rejection and signal efficiency differs across these three regions, and the choice of region determines which clusters remain signal-enriched. Fig.~\ref{fig:clusters_comp} shows the cluster composition i.e the fraction of events of each process that belongs to a given process ($tch$, $tbw$ and QCD), for the sample without any selection (top left), SR-I (top right), SR-II (bottom left), SR-III (bottom right). Because each selection changes which events enter the clusters, the purity of each cluster changes with the region. The more restrictive selection of SR-III removes most of the $tbW$ contributions, with very high $tch$ purity. SR-II retains a larger fraction of the background and SR-I lies between the two. For Method II (cluster analysis), we establish a baseline by computing the expected signal yield in each cluster region (C-0 through C-6) using the expression $\sigma \times \text{BR}(t \to cH) \times \mathcal{L} \times \epsilon$, where $\epsilon$ is the fraction of test sample events in each cluster that pass the baseline signal-region selection.
%\tcb{As a baseline case, for Method II (Cluster analysis) we calculate the signal significance by estimating the effective number of events captured in each cluster region C-0 to C-6, and using the following formula:} $\sigma \times \mathcal{BR}(t\to cH) \times \mathcal{L} \times \epsilon$ where $\epsilon$ denotes the number of events passing the baseline requirements for a signal region for each cluster over the total number of test samples. This corresponding to SR-III along with $M_{b-jet1,b-jet2} =[100,160]$ GeV selection is shown for $\mathcal{BR}(t\to cH) =0.1\%$ in Tab.~\ref{tab:yield_tab}
Table~\ref{tab:yield_tab} presents this result for SR-III with the requirement $M_{b-jet1,b-jet2} = [100,160]$ GeV, evaluated at $\mathcal{BR}(t\to cH) = 0.1\%$.

\begin{table}[htbp]
    \centering
    \resizebox{\textwidth}{!}{%
    \begin{tabular}{|c|c|c|c|c|c|c|c|c|c|c|}
        \hline
                & C-0 & C-1 & C-2 & C-3 & C-4 & C-5 & C-6 & Total Yields & $\mathbf{\mathcal{BR}}(t \rightarrow c H)$ & $\mathbf{\mathcal{S}}(\sigma_B = 0\%)$ \\
        \hline
        Dataset C    & 0.2 & --   &  3.7& --  & -- & --  & -- & \multirow{2}{*}{$S=39.7$} &  & \\
        \cline{1-8}
        Dataset E  & 2.2 & -- & 33.5& -- & -- & -- & -- &                     & 0.1\% & 2.43 \\
        \cline{1-9}
        Dataset B    & 3.6 & --     & 22.7 & --   & -- & --    & -- & \multirow{2}{*}{$B=254$} & &\\
        \cline{1-8}
        Dataset D & 14.6 & --   & 213 & --   & -- & -- & -- &                &        &      \\
        \hline
    \end{tabular}%
    }
    \caption{Effective number of signal (Dataset C, E) and background (Dataset B, D) events in each cluster for SR-III along with $M_{b-jet1,b-jet2} =[100,160]$ GeV.}
    \label{tab:yield_tab}
\end{table}

\begin{figure}[htb!]
    \centering
    \includegraphics[width=0.5\linewidth]{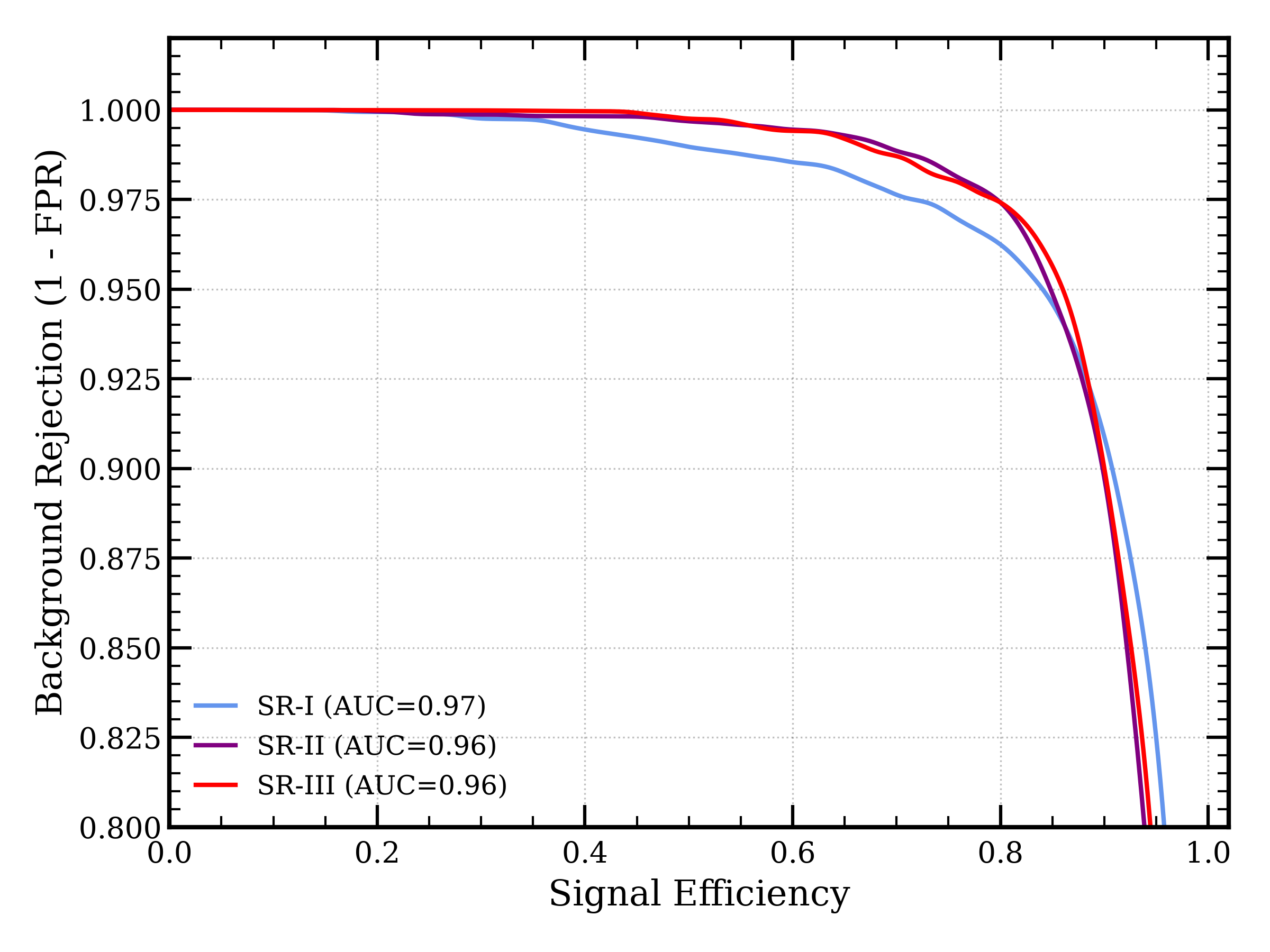}
    \caption{ROC corresponding to SR-I, SR-II, SR-III.}
    \label{fig:roc_cl}
\end{figure}

To test whether these regions improve the separation of signal from background beyond the clustering itself, we perform a ROC analysis using only the events passing each selection in Tab.~\ref{tab:SR}. The classifier is trained and evaluated on these reduced samples, using the features associated with the corresponding cluster-selected regions.
The resulting ROC curves in Fig.~\ref{fig:roc_cl} show that the cluster-based selections improve the discrimination between signal and background relative to the inclusive sample. The AUC increases from $0.94$ for the inclusive sample to $\sim 0.97$ for SR-I\footnote{The LightGBM configuration adopted is extended to include L1 and L2 regularization parameters with values 0.1, 1.0 respectively along with the other parameters mentioned previously. The number of trees is set by early stopping on the validation binary log-loss. Class-balancing event weights are applied in both training and validation, so that signal and background contribute equally to the fit and to the stopping criterion.}. These results indicate that the regions identified in the embedding can define physically motivated signal regions with enhanced signal-background separation.

To translate classifier performance into sensitivity of FCNC interactions, the signal significance is calculated for $3~ \text{ab}^{-1}$ HL-LHC luminosity using Asimov profile-likelihood significance~\cite{Cowan:2010js}
\begin{equation}
\mathbf{\mathcal{S}} =\sqrt{2\left[
(S+B)\ln\left(\frac{(S+B)(B+\delta_B^2)}{B^2+(S+B)\delta_B^2}\right)
-\frac{B^2}{\delta_B^2}\ln\left(1+\frac{\delta_B^2 S}{B(B+\delta_B^2)}\right)
\right]},
\label{eq:significance}
\end{equation}
where $S$ and $B$ denote signal and background yields, respectively, and $\delta_{B}$ is the systematic uncertainty in background estimation, which is considered $0\%$ and $10\%$ of $B$.

The yields in each signal region are obtained from the cross section times branching ratio, the luminosity and the selection efficiency of each process $i$,
\begin{equation}
N_i^{\mathrm{SR}}=\sigma_i\,\cdot \mathrm{BR}_i\,\cdot \mathcal{L}\,\cdot \epsilon^{\mathrm{SR}}_i,\qquad
\epsilon^{\mathrm{SR}}_i=\frac{N_i^{\mathrm{pass\ SR}}}{N_i^{\mathrm{total}}},
\end{equation}
and summed over the signal processes ($tch$, $tt\text{-}tch$) to give $S_{\mathrm{SR}}$ and over the background processes ($tbW$, $tt\text{-}tbW$) to give $B_{\mathrm{SR}}$. Applying a classifier selection with threshold $t$ further reduces these yields by the classifier efficiencies $\epsilon_S^t$ and $\epsilon_B^t$,
\begin{equation}
S_t=S_{\mathrm{SR}}\,\cdot \epsilon^{t}_S=\sigma\,\cdot \mathrm{BR}\,\cdot \mathcal{L}\,\cdot \epsilon^{\mathrm{SR}} \cdot \epsilon^{t}_S,\qquad
B_t=B_{\mathrm{SR}}\,\cdot \epsilon^{t}_B=\sigma\,\cdot \mathrm{BR}\,\cdot \mathcal{L}\,\cdot \epsilon^{\mathrm{SR}}\cdot \epsilon^{t}_B,
\end{equation}
where the classifier efficiencies are computed with the physical event weights. For a consistent comparison among the three signal regions, threshold is chosen on the validation sample by scanning the weighted ROC curve and maximizing signal efficiency for $\delta_B=0$, with the requirement of background yield > 5 events so that the optimum is not driven by a statistically unreliable yield.

\begin{figure}[htbp]
  \centering
  % --- Left Side: Table ---
  \begin{minipage}[b]{0.48\textwidth}
    \centering
    \resizebox{\textwidth}{!}{%
    \begin{tabular}{|l|c|c|c|}
    \toprule 
    \makecell{\textbf{Signal} \\ \textbf{Region}} & $\mathbf{ \mathcal{BR}}(t \rightarrow c H)$ & $\mathbf{\mathcal{S}} (\delta_B =0\%)$ & $\mathbf{\mathcal{S}} (\delta_B = 10\%)$\\
    \midrule
    \multirow{2}{*} {SR-I}      & 0.1\% & 5.78  & 5.5 \\ % B =6 , S=19
                            & 0.05\% & 3.23 & 3.1\\  % B=6, S=6
                            & 0.03\% &  2.05 & 1.99\\ % B =6, S= 5  
    \midrule
    % \multirow{2}{*} {SR-II}    & 0.1\% & 2.63\\ % B = 25 , S = 
    %                             & 0.05\% & 1.32\\ % B = 25, S = 14  
    %                             & 0.03\% & 0.79\\ % B = 25, S = 9
    %\midrule
    \multirow{2}{*} {SR-II}    & 0.1\% & 3.9 & 2.48\\ %  B = 134, S = 48 ,
                            & 0.05\% & 2.0 & 1.29\\  % B = 133 ; S 14 
                            & 0.03\% & 1.21 & 0.79\\ % B = 23, S = 14
    \midrule                            
    \multirow{2}{*} {SR-III}    & 0.1\% & 7.68 & 7.25\\ % B = 6 , S = 27
                            & 0.05\% & 4.38 & 4.18\\  % B = 6 ; S = 14
                            & 0.03\% & 2.82 & 2.7\\ % B = 6, S = 8                            
    \bottomrule
    \end{tabular}
    }
    \captionof{table}{Expected signal significance $\mathcal{S}$ at $\mathcal{L}=3~\text{ab}^{-1}$ for SR-I, SR-II and SR-III, for $\mathcal{BR}(t\to cH)=0.1\%$, $0.05\%$ and $0.03\%$. Values are given after the classifier selection, for background systematic uncertainties of $\delta_B=0\%$ and $10\%$. The signal-to-background ratios after the signal-region selection and before the classifier are $S/B=0.0021$, $0.0016$ and $0.0027$ for SR-I, SR-II and SR-III, respectively.}
    \label{tab:sigma}
  \end{minipage}
  \hfill % Adds horizontal space between the two minipages
  % --- Right Side: Figure ---
  \begin{minipage}[b]{0.48\textwidth}
    \centering
    \includegraphics[width=\linewidth]{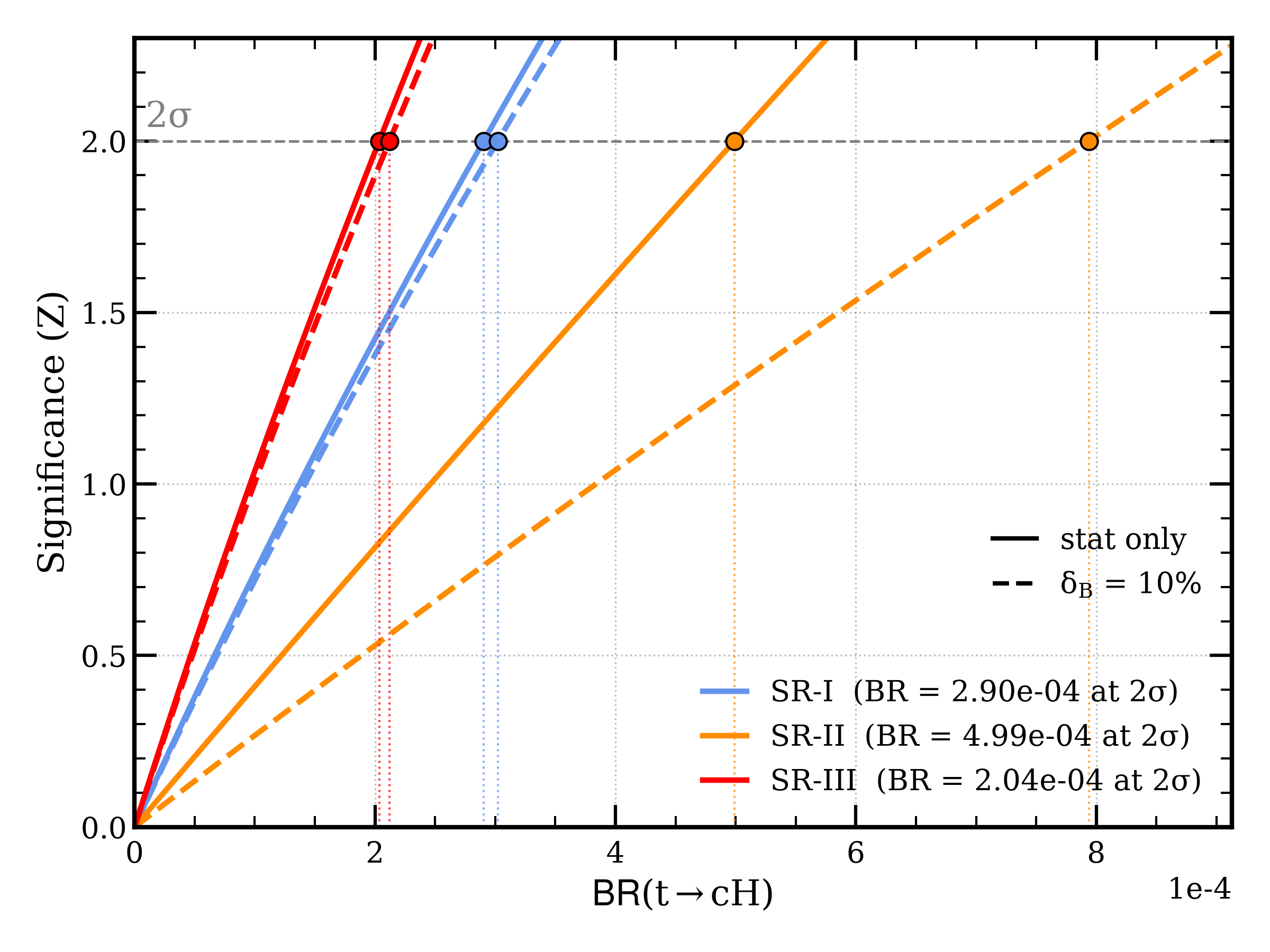}
    \captionof{figure}{Expected significance as a function of $\mathcal{BR}(t\to cH)$ at $\mathcal{L}=3~\text{ab}^{-1}$ for SR-I (blue), SR-II (orange) and SR-III (red), for $\delta_B=0\%$ (solid) and $\delta_B=10\%$ (dashed). The dots mark the branching ratio at which a $2\sigma$ significance is reached for each signal region.}
    \label{fig:BR_reach}
  \end{minipage}
\end{figure}

% The $S$ and $B$ surviving a classifier threshold $t$ for different signal regions are obtained from the corresponding classifier output as,
% \begin{equation}
% S(t)=\sum_{\substack{i\in S\ y_i^{\rm clf}>t}}w_i,
% \qquad
% B(t)=\sum_{\substack{i\in B\ y_i^{\rm clf}>t}}w_i.
% \label{eq:weighted_yields}
% \end{equation}
% The resulting yields are used to evaluate the expected significance as a function of the classifier threshold from Eq.~\ref{eq:significance}. The working point is chosen by maximizing the significance for the $10\%$ systematic uncertainty case. The corresponding significance without systematic uncertainty is also retained for comparison, given In Tab.~\ref{tab:sigma}.

The significance is evaluated for three branching ratios, $\mathcal{BR}(t\to cH)=0.1\%$, $0.05\%$ and $0.03\%$ given in Tab.~\ref{tab:sigma}. SR-III provides the best sensitivity in probing the new physics contributions to the top FCNC decay rate where an expected significance of $\mathbf{\mathcal{S}}=4.18$ can be achieved for 0.05\% branching ratio ($\delta_B=10\%$). Also,  a competitive significance of $\mathbf{\mathcal{S}}=3.1$ is obtained for SR-I for the same branching fraction. %\tcb{The expected number of S events for $0.1\%, 0.05\%, %0.03\%$ is 23, 25, 7, while the B is 6 for SR-II.} 
We estimate the reach of this methodology for the SRs in the FCNC branching ratio for which a $2\sigma$ significance can be achieved at $\mathcal{L}=3~\text{ab}^{-1}$. Since the signal rate is proportional to the FCNC branching ratio while the SM background is independent of it, these yields can be extrapolated to other values of $\mathcal{BR}$ without repeating the full analysis, keeping the classifier threshold fixed. The best reach is obtained in SR-III, with $\mathcal{BR}(t\to cH)\simeq 2.0\times10^{-4}$ for ($\delta_B = 0\%$) and $\simeq 2.9\times10^{-4}$ for SR-I. The SR-II and SR-III are nearly insensitive to $\delta_B$ whereas SR-II, with a larger residual background, is affected much more strongly as shown in Fig.~\ref{fig:BR_reach}.

% \begin{table}[htbp]
%     \centering
%     \resizebox{\textwidth}{!}{%
%     \begin{tabular}{|c|c|c|c|c|c|c|c|c|c|c|}
%         \hline
%                 & C-0     & C-1     & C-2  & C-3     & C-4    & C-5 & C-6   & Total Yields  & $\mathbf{ \mathcal{BR}}(t \rightarrow c H)$  & $\mathbf{\mathcal{S}}(\sigma_B =0\%))$\\
%         \hline
%         tch     & --      & 8014  & --  & 951   & --     & 175       & --  & \multirow{2}{}{S=169508} & 0.1\% & 4.26\\
%         \cline{1-8}
%         tttch   &--  & 140067 & -- & 17597  & --    & 2704          & --   &                       & 0.05\% & 2.15\\
%         \cline{1-9}
%         tbw     &  --      &  68    & --   & 13    & --    & 3     & --  & \multirow{2}{}{B =1525}\\
%         \cline{1-8}
%         tttbw & -- & 1184 & -- & 154   & -- & 103          & --  \\
%         \hline
%     \end{tabular}
%     }
%     \caption{Effective number of events in each cluster for SR-II }
%     \label{tab:yield_tab}
% \end{table}

% Needs in the preamble: \usepackage{graphicx}  \usepackage{multirow}
%This is for SR3

% \subsection{Error reconstruction analysis}
% \section{An application to single exotic vectorlike $Y$ quark}

\section{Summary and Outlook} 
\label{sec:summary}

Rare top-quark decays are one of the few areas where the SM prediction is so suppressed that any observed signal would point directly to new flavour dynamics. For $t\to cH$ the SM rate lies about ten orders of magnitude below the sensitivity of the LHC, while well-motivated extensions such as R-parity-violating supersymmetry (SUSY), general or Type-III Two-Higgs-Doublet Models (2HDM) can lift it into the experimentally accessible $10^{-4}$--$10^{-3}$ range. The Run-2 searches have already pushed the bound below the per-mille level \cite{ATLAS:2023gg,CMS:2024ss}. The majority of these analysis rely on supervised multivariate classifiers. The gains at HL-LHC can come from better background modeling and extracting more information besides improvement in statistics which motivates strategies in unsupervised, weakly supervised domain.

In this article we studied $t\to cH$ with $H\to b\bar b$ in the boosted regime, using a very high-dimensional description of the top jet that combines jet substructure, heavy-flavour tagging, displaced-track and secondary-vertex information, and energy-correlation observables. Two-dimensional $t$-SNE and UMAP embeddings of this space retain substantial signal--background information which is tested in a LightGBM classifier trained on these embedding coordinates alone reaches AUC values of about 0.90 and 0.94, respectively. The better UMAP performance is accompanied by a closer match between distances in the original and embedded spaces.  
Feature-association studies show that the embedding geometry is governed by physically meaningful quantities, namely $b$-jet multiplicity, the $b\bar b$ invariant mass near $m_H$ and displaced-vertex activity. $K$-means clustering of the embedding gives stable regions, with signal-enriched clusters sitting where these features are largest. Three signal regions built from the observables that characterize these clusters improve signal--background separation over the inclusive sample. The most restrictive selection, SR-III, gives the best projected HL-LHC sensitivity, with an expected significance of about 4.18 (2.7) for
$\mathcal{B}(t\to cH)=0.05\%$ (0.03\%) and $\delta_B = 10\%$ background systematic uncertainty. 

The approach extends naturally beyond this channel. The same observables and embedding workflow can be applied to $t\to q\gamma$ and $t\to qg$, where the energy-correlation observables should play a larger role because the final state is a single object recoiling against a jet. More generally, because the embedding is performed without class labels, it could be trained on a background-dominated sample, so that signal-like events show up as unexpected structure, in the spirit of the weakly supervised and
anomaly-detection searches now being performed in ATLAS.

%\section{Acknowledgments}
%AC acknowledges the financial support from the Department of Science and Technology, Government of India, under Grant No. IFA18-PH 224 (INSPIRE Faculty Award).

%\section{Appendix}

% \subsection{Test of track 2D \& 3D impact parameter} \label{APP:lifetime}
% The non-Gaussian tails in the distribution in Fig.~\ref{fig:IP} are due to particles in the jet with long lifetime. Tracks from b- and c- jets show an asymmetric distribution at positive values, reflecting the long lifetimes of B and charm hadrons.

% \begin{figure}[htb!]
% 	\centering
% 	\includegraphics[scale=0.5]{figure/IP.png}
% 	\caption{2D and 3D Impact Parameter Significance from the displaced tracks associated with the $b$-, $c$- tagged \& light jets for existing $tch, tbW$ channels with updated methodology. The tracks are sorted by their significance values.}
% \label{fig:IP}
% \end{figure}

\newpage
%=========================================================
\bibliographystyle{unsrturl}
\bibliography{reference}

@article{Chowdhury:2025mul,
    author = "Chowdhury, Shreecheta and Chakraborty, Amit and Dutta, Saunak",
    title = "{Probes of anomalous events at LHC with self-organizing maps}",
    eprint = "2503.09247",
    archivePrefix = "arXiv",
    primaryClass = "hep-ph",
    doi = "10.1140/epjc/s10052-025-14694-w",
    journal = "Eur. Phys. J. C",
    volume = "85",
    number = "9",
    pages = "964",
    year = "2025"
}

@article{Kao:2011aa,
    author = "Kao, Chung and Cheng, Hai-Yang and Hou, Wei-Shu and Sayre, Joshua",
    title = "{Top Decays with Flavor Changing Neutral Higgs Interactions at the LHC}",
    eprint = "1112.1707",
    archivePrefix = "arXiv",
    primaryClass = "hep-ph",
    reportNumber = "OU-HEP-110923",
    doi = "10.1016/j.physletb.2012.08.032",
    journal = "Phys. Lett. B",
    volume = "716",
    pages = "225--230",
    year = "2012"
}

@article{McInnes2018, 
    doi = {10.21105/joss.00861}, 
    url = {https://doi.org/10.21105/joss.00861}, 
    year = {2018}, 
    publisher = {The Open Journal}, 
    volume = {3}, 
    number = {29}, 
    pages = {861}, 
    author = {McInnes, Leland and Healy, John and Saul, Nathaniel and Großberger, Lukas}, 
    title = {UMAP: Uniform Manifold Approximation and Projection}, 
    journal = {Journal of Open Source Software} 
}

@inproceedings{Ester1996,
    author = {Ester, Martin and Kriegel, Hans-Peter and Sander, J{\"o}rg and Xu, Xiaowei},
    title = {A density-based algorithm for discovering clusters in large spatial databases with noise},
    year = {1996},
    publisher = {AAAI Press},
    booktitle = {Proceedings of the Second International Conference on Knowledge Discovery and Data Mining},
    pages = {226–231},
    numpages = {6},
    location = {Portland, Oregon},
    series = {KDD'96}
}

@article{k-means,
  author={Kanungo, T. and Mount, D.M. and Netanyahu, N.S. and Piatko, C.D. and Silverman, R. and Wu, A.Y.},
  journal={IEEE Transactions on Pattern Analysis and Machine Intelligence}, 
  title={An efficient k-means clustering algorithm: analysis and implementation}, 
  year={2002},
  volume={24},
  number={7},
  pages={881-892},
  doi={10.1109/TPAMI.2002.1017616}
}

@article{Park:2022zov,
    author = "Park, Sang Eon and Harris, Philip and Ostdiek, Bryan",
    title = "{Neural embedding: learning the embedding of the manifold of physics data}",
    eprint = "2208.05484",
    archivePrefix = "arXiv",
    primaryClass = "hep-ph",
    doi = "10.1007/JHEP07(2023)108",
    journal = "JHEP",
    volume = "07",
    pages = "108",
    year = "2023"
}

@article{McInnes2017, 
    doi = {10.21105/joss.00205}, 
    url = {https://doi.org/10.21105/joss.00205}, 
    year = {2017}, 
    publisher = {The Open Journal}, 
    volume = {2}, 
    number = {11}, 
    pages = {205}, 
    author = {McInnes, Leland and Healy, John and Astels, Steve}, 
    title = {hdbscan: Hierarchical density based clustering}, 
    journal = {Journal of Open Source Software} 
}

@article{Linderman2019b,
    author = {Linderman, George C. and Steinerberger, Stefan},
    title = {Clustering with t-SNE, Provably},
    journal = {SIAM Journal on Mathematics of Data Science},
    volume = {1},
    number = {2},
    pages = {313-332},
    year = {2019},
    doi = {10.1137/18M1216134},
    url = {https://doi.org/10.1137/18M1216134},
    eprint = {https://doi.org/10.1137/18M1216134}
}

@article{Policar2024,
 title={openTSNE: A Modular Python Library for t-SNE Dimensionality Reduction and Embedding},
 volume={109},
 url={https://www.jstatsoft.org/index.php/jss/article/view/v109i03},
 doi={10.18637/jss.v109.i03},
 number={3},
 journal={Journal of Statistical Software},
 author={Poličar, Pavlin G. and Stražar, Martin and Zupan, Blaž},
 year={2024},
 pages={1–30}
}

@article{Dillon:2022tmm,
    author = "Dillon, Barry M. and Mastandrea, Radha and Nachman, Benjamin",
    title = "{Self-supervised anomaly detection for new physics}",
    eprint = "2205.10380",
    archivePrefix = "arXiv",
    primaryClass = "hep-ph",
    doi = "10.1103/PhysRevD.106.056005",
    journal = "Phys. Rev. D",
    volume = "106",
    number = "5",
    pages = "056005",
    year = "2022"
}

@article{Fuks:2026onk,
    author = "Fuks, Benjamin and Hammad, A. and Jueid, Adil and Nojiri, Mihoko",
    title = "{Improving Sensitivity to Rare Processes at the LHC with Geodesic-Aware Graph Neural Networks}",
    eprint = "2611.24091",
    archivePrefix = "arXiv",
    primaryClass = "hep-ph",
    month = "11",
    year = "2026"
}

@article{Becht:2019,
author = {Becht, Etienne and McInnes, Leland and Healy, John and Dutertre, Charles-Antoine and Kwok, Immanuel and Ng, Lai Guan and Ginhoux, Florent and Newell, Evan},
year = {2019},
month = {01},
pages = {},
title = {Dimensionality reduction for visualizing single-cell data using UMAP},
volume = {37},
journal = {Nature Biotechnology},
doi = {10.1038/nbt.4314}
}

@article{Wattenberg:2016,
author = {Wattenberg, Martin and Viégas, Fernanda and Johnson, Ian},
year = {2016},
month = {10},
pages = {},
title = {How to Use t-SNE Effectively},
volume = {1},
journal = {Distill},
doi = {10.23915/distill.00002}
}

@article{DAgnolo:2025qqr,
    author = "D'Agnolo, Raffaele Tito and Glioti, Alfredo and Rigo, Gabriele and Valenti, Alessandro",
    title = "{Intrinsic dimension of collider events and model-independent searches in 100 dimensions}",
    eprint = "2511.20760",
    archivePrefix = "arXiv",
    primaryClass = "hep-ph",
    doi = "10.1103/b88w-s5kl",
    journal = "Phys. Rev. D",
    volume = "114",
    number = "1",
    pages = "016022",
    year = "2026"
}

@inproceedings{lgm2017,
author = {Ke, Guolin and Meng, Qi and Finley, Thomas and Wang, Taifeng and Chen, Wei and Ma, Weidong and Ye, Qiwei and Liu, Tie-Yan},
title = {LightGBM: a highly efficient gradient boosting decision tree},
year = {2017},
isbn = {9781510860964},
publisher = {Curran Associates Inc.},
address = {Red Hook, NY, USA},
booktitle = {Proceedings of the 31st International Conference on Neural Information Processing Systems},
pages = {3149–3157},
numpages = {9},
location = {Long Beach, California, USA},
series = {NIPS'17}
}

@article{Cowan:2010js,
    author = "Cowan, Glen and Cranmer, Kyle and Gross, Eilam and Vitells, Ofer",
    title = "{Asymptotic formulae for likelihood-based tests of new physics}",
    eprint = "1007.1727",
    archivePrefix = "arXiv",
    primaryClass = "physics.data-an",
    doi = "10.1140/epjc/s10052-011-1554-0",
    journal = "Eur. Phys. J. C",
    volume = "71",
    pages = "1554",
    year = "2011",
    note = "[Erratum: Eur.Phys.J.C 73, 2501 (2013)]"
}

@article{Eilam:1990zc,
  title = {Rare decays of the top quark in the standard and two-Higgs-doublet models},
  author = {Eilam, G. and Hewett, J. L. and Soni, A.},
  journal = {Phys. Rev. D},
  volume = {44},
  issue = {5},
  pages = {1473--1484},
  numpages = {0},
  year = {1991},
  month = {Sep},
  publisher = {American Physical Society},
  doi = {10.1103/PhysRevD.44.1473},
  url = {https://link.aps.org/doi/10.1103/PhysRevD.44.1473}
}

@article{CMS:2024ss,
    author = "Hayrapetyan, Aram and others",
    collaboration = "CMS",
    title = "{Search for flavor-changing neutral current interactions of the top quark mediated by a Higgs boson in proton-proton collisions at 13 TeV}",
    eprint = "2407.15172",
    archivePrefix = "arXiv",
    primaryClass = "hep-ex",
    reportNumber = "CMS-TOP-22-002, CERN-EP-2024-174",
    doi = "10.1103/95q6-vvlp",
    journal = "Phys. Rev. D",
    volume = "112",
    number = "3",
    pages = "032008",
    year = "2025"
}

@article{Farina:2018fyg,
    author = "Farina, Marco and Nakai, Yuichiro and Shih, David",
    title = "{Searching for New Physics with Deep Autoencoders}",
    eprint = "1808.08992",
    archivePrefix = "arXiv",
    primaryClass = "hep-ph",
    doi = "10.1103/PhysRevD.101.075021",
    journal = "Phys. Rev. D",
    volume = "101",
    number = "7",
    pages = "075021",
    year = "2020"
}

@article{Bostanabad:2025,
    author = "Ghasemi Bostanabad, Meisam and Mohammadi Najafabadi, Mojtaba",
    title = "{Machine learning approaches to top quark flavor-changing four-fermion interactions in trilepton signals at the LHC}",
    eprint = "2502.18667",
    archivePrefix = "arXiv",
    primaryClass = "hep-ph",
    doi = "10.1103/mk8x-nrpn",
    journal = "Phys. Rev. D",
    volume = "111",
    number = "11",
    pages = "112003",
    year = "2025"
}

@article{tcZ:2023,
    author = {Cremer, Lucas and Erdmann, Johannes and Harnik, Roni and Sp{\"a}h, Jan Lukas and Stamou, Emmanuel},
    title = "{Leveraging on-shell interference to search for FCNCs of the top quark and the Z boson}",
    eprint = "2305.12172",
    archivePrefix = "arXiv",
    primaryClass = "hep-ph",
    reportNumber = "DO-TH 23/04, FERMILAB-PUB-23-261-T",
    doi = "10.1140/epjc/s10052-023-11982-1",
    journal = "Eur. Phys. J. C",
    volume = "83",
    number = "9",
    pages = "871",
    year = "2023"
}

@article{tqg:2025,
    author = "Ko, Byeonghak and Heo, Jeewon and Jang, Woojin and Lee, Jason Sang Hun and Roh, Youn Jung and Watson, Ian James and Yang, Seungjin",
    title = "{Identification of tqg flavor-changing neutral current interactions using machine learning techniques}",
    eprint = "2502.04844",
    archivePrefix = "arXiv",
    primaryClass = "hep-ph",
    doi = "10.1007/s40042-024-01277-3",
    journal = "J. Korean Phys. Soc.",
    volume = "86",
    number = "4",
    pages = "269--279",
    year = "2025"
}

@article{Fuks:2025dl,
    author = "Fuks, Benjamin and Garg, Sumit K. and Hammad, A. and Jueid, Adil",
    title = "{Deep learning approaches to top FCNC couplings to photons at the LHC}",
    eprint = "2507.17807",
    archivePrefix = "arXiv",
    primaryClass = "hep-ph",
    reportNumber = "CTPU-PTC-25-16",
    doi = "10.1007/JHEP02(2026)021",
    journal = "JHEP",
    volume = "02",
    pages = "021",
    year = "2026"
}

@article{CMS:2017bhz,
    author = "Sirunyan, Albert M and others",
    collaboration = "CMS",
    title = "{Search for the flavor-changing neutral current interactions of the top quark and the Higgs boson which decays into a pair of b quarks at $\sqrt{s}=$ 13 TeV}",
    eprint = "1712.02399",
    archivePrefix = "arXiv",
    primaryClass = "hep-ex",
    reportNumber = "CMS-TOP-17-003, CERN-EP-2017-309",
    doi = "10.1007/JHEP06(2018)102",
    journal = "JHEP",
    volume = "06",
    pages = "102",
    year = "2018"
}

@article{CMS:2021bb,
    author = "Tumasyan, Armen and others",
    collaboration = "CMS",
    title = "{Search for flavor-changing neutral current interactions of the top quark and the Higgs boson decaying to a bottom quark-antiquark pair at $ \sqrt{s} $ = 13 TeV}",
    eprint = "2112.09734",
    archivePrefix = "arXiv",
    primaryClass = "hep-ex",
    reportNumber = "CMS-TOP-19-002, CERN-EP-2021-241",
    doi = "10.1007/JHEP02(2022)169",
    journal = "JHEP",
    volume = "02",
    pages = "169",
    year = "2022"
}

@article{ATLAS:2023gg,
    author = "Aad, Georges and others",
    collaboration = "ATLAS",
    title = "{Search for flavour-changing neutral tqH interactions with H {\textrightarrow} {\ensuremath{\gamma}}{\ensuremath{\gamma}} in pp collisions at $ \sqrt{s} $ = 13 TeV using the ATLAS detector}",
    eprint = "2309.12817",
    archivePrefix = "arXiv",
    primaryClass = "hep-ex",
    reportNumber = "CERN-EP-2023-204",
    doi = "10.1007/JHEP12(2023)195",
    journal = "JHEP",
    volume = "12",
    pages = "195",
    year = "2023"
}

@article{ATLAS:2022tautau,
    author = "Aad, Georges and others",
    collaboration = "ATLAS",
    title = "{Search for flavour-changing neutral current interactions of the top quark and the Higgs boson in events with a pair of {\ensuremath{\tau}}-leptons in pp collisions at $ \sqrt{s} $ = 13 TeV with the ATLAS detector}",
    eprint = "2208.11415",
    archivePrefix = "arXiv",
    primaryClass = "hep-ex",
    reportNumber = "CERN-EP-2022-123",
    doi = "10.1007/JHEP06(2023)155",
    journal = "JHEP",
    volume = "2306",
    pages = "155",
    year = "2023"
}

@article{ATLAS:2022bb,
    author = "Aad, Georges and others",
    collaboration = "ATLAS",
    title = "{Search for a new scalar resonance in flavour-changing neutral-current top-quark decays $t \rightarrow qX$ ($q=u,c$), with $X \rightarrow b\bar{b}$, in proton-proton collisions at $\sqrt{s}=13$ TeV with the ATLAS detector}",
    eprint = "2301.03902",
    archivePrefix = "arXiv",
    primaryClass = "hep-ex",
    reportNumber = "CERN-EP-2022-176",
    doi = "10.1007/JHEP07(2023)199",
    journal = "JHEP",
    volume = "07",
    pages = "199",
    year = "2023"
}

@inproceedings{Snowmass:2013top,
    author = "Agashe, K. and others",
    collaboration = "Top Quark Working Group",
    title = "{Working Group Report: Top Quark}",
    booktitle = "{Snowmass 2013}: {Snowmass on the Mississippi}",
    eprint = "1311.2028",
    archivePrefix = "arXiv",
    primaryClass = "hep-ph",
    month = "11",
    year = "2013"
}

@article{Aguilar-Saavedra:2004mfd,
    author = "Aguilar-Saavedra, J. A.",
    editor = "del Aguila, F. and Pittau, R. and Djouadi, A. and Papadopoulos, C. G.",
    title = "{Top flavor-changing neutral interactions: Theoretical expectations and experimental detection}",
    eprint = "hep-ph/0409342",
    archivePrefix = "arXiv",
    journal = "Acta Phys. Polon. B",
    volume = "35",
    pages = "2695--2710",
    year = "2004"
}

@article{ATLAS:2018jqi,
    author = "Aaboud, Morad and others",
    collaboration = "ATLAS",
    title = "{Search for top-quark decays $t \to Hq$ with 36 fb$^{-1}$ of $pp$ collision data at $\sqrt{s}=13$ TeV with the ATLAS detector}",
    eprint = "1812.11568",
    archivePrefix = "arXiv",
    primaryClass = "hep-ex",
    reportNumber = "CERN-EP-2018-295",
    doi = "10.1007/JHEP05(2019)123",
    journal = "JHEP",
    volume = "05",
    pages = "123",
    year = "2019"
}

@inproceedings{Arthur2007,
author = {Arthur, David and Vassilvitskii, Sergei},
title = {k-means++: the advantages of careful seeding},
year = {2007},
isbn = {9780898716245},
publisher = {Society for Industrial and Applied Mathematics},
address = {USA},
booktitle = {Proceedings of the Eighteenth Annual ACM-SIAM Symposium on Discrete Algorithms},
pages = {1027–1035},
numpages = {9},
location = {New Orleans, Louisiana},
series = {SODA '07}
}

@article{Tibshirani2001,
journal={Journal of the Royal Statistical Society Series B},
author={Robert Tibshirani and Guenther Walther and Trevor Hastie},
title={Estimating the number of clusters in a data set via the gap statistic},
year={2001},
month={None},
pages={411-423},
volume={63},
number={2},
doi={10.1111/1467-9868.00293},
url={https://ideas.repec.org/a/bla/jorssb/v63y2001i2p411-423.html},
}

@article{Hubert1985,
  author  = {Hubert, Lawrence and Arabie, Phipps},
  title   = {Comparing partitions},
  journal = {Journal of Classification},
  volume  = {2},
  number  = {1},
  pages   = {193--218},
  year    = {1985},
  doi     = {10.1007/BF01908075}
}

@article{Davies1979,
  author={Davies, David L. and Bouldin, Donald W.},
  journal={IEEE Transactions on Pattern Analysis and Machine Intelligence}, 
  title={A Cluster Separation Measure}, 
  year={1979},
  volume={PAMI-1},
  number={2},
  pages={224-227},
  doi={10.1109/TPAMI.1979.4766909}
}

@article{Calinski1974,
author = {Caliński, Tadeusz and Harabasz, J},
year = {2007},
month = {06},
pages = {1-27},
title = {A dendrite method for cluster analysis},
volume = {3},
journal = {Communications in Statistics},
doi = {10.1080/03610927408827101}
}

@article{Rousseeuw1987,
title = {Silhouettes: A graphical aid to the interpretation and validation of cluster analysis},
journal = {Journal of Computational and Applied Mathematics},
volume = {20},
pages = {53-65},
year = {1987},
issn = {0377-0427},
doi = {https://doi.org/10.1016/0377-0427(87)90125-7},
url = {https://www.sciencedirect.com/science/article/pii/0377042787901257},
author = {Peter J. Rousseeuw},
}

@article{Policar2021,
    author = {Poličar, Pavlin and Stražar, Martin and Zupan, Blaz},
    year = {2021},
    month = {08},
    pages = {},
    title = {Embedding to reference t-SNE space addresses batch effects in single-cell classification},
    volume = {112},
    journal = {Machine Learning},
    doi = {10.1007/s10994-021-06043-1}
}

@InProceedings{vanderMaaten2009,
  title = 	 {Learning a Parametric Embedding by Preserving Local Structure},
  author = 	 {van der Maaten, Laurens},
  booktitle = 	 {Proceedings of the Twelfth International Conference on Artificial Intelligence and Statistics},
  pages = 	 {384--391},
  year = 	 {2009},
  editor = 	 {van Dyk, David and Welling, Max},
  volume = 	 {5},
  series = 	 {Proceedings of Machine Learning Research},
  address = 	 {Hilton Clearwater Beach Resort, Clearwater Beach, Florida USA},
  month = 	 {16--18 Apr},
  publisher =    {PMLR},
  url = 	 {https://proceedings.mlr.press/v5/maaten09a.html}
}

@article{vanderMaaten2008,
  author  = {Laurens van der Maaten and Geoffrey Hinton},
  title   = {Visualizing Data using t-SNE},
  journal = {Journal of Machine Learning Research},
  year    = {2008},
  volume  = {9},
  number  = {86},
  pages   = {2579--2605},
  url     = {http://jmlr.org/papers/v9/vandermaaten08a.html}
}

@article{PhysRevE.69.066138,
  title = {Estimating mutual information},
  author = {Kraskov, Alexander and St{\"o}gbauer, Harald and Grassberger, Peter},
  journal = {Phys. Rev. E},
  volume = {69},
  issue = {6},
  pages = {066138},
  numpages = {16},
  year = {2004},
  month = {Jun},
  publisher = {American Physical Society},
  doi = {10.1103/PhysRevE.69.066138},
  url = {https://link.aps.org/doi/10.1103/PhysRevE.69.066138}
}

@article{Ellis:2012zp,
    author = "Ellis, Stephen D. and Roy, Tuhin S. and Scholtz, Jakub",
    title = "{Phenomenology of Photon-Jets}",
    eprint = "1210.3657",
    archivePrefix = "arXiv",
    primaryClass = "hep-ph",
    doi = "10.1103/PhysRevD.87.014015",
    journal = "Phys. Rev. D",
    volume = "87",
    number = "1",
    pages = "014015",
    year = "2013"
}

@article{Solanki:2953961,
      author        = "Solanki, P",
      collaboration = "CMS",
      title         = "{Track and vertex reconstruction with timing in CMS for
                       the HL-LHC phase}",
      journal       = "JINST",
      volume        = "21",
      number        = "01",
      pages         = "C01048",
      year          = "2026",
      url           = "https://cds.cern.ch/record/2953961",
      doi           = "10.1088/1748-0221/21/01/C01048",
}

@article{Butler:2019rpu,
  author       = {Butler, Joel N. and Tabarelli de Fatis, Tommaso},
  title        = {A MIP Timing Detector for the CMS Phase-2 Upgrade},
  url          = {https://www.osti.gov/biblio/1831847},
  journal      = {TBD},
  place        = {United States},
  year         = {2019},
  month        = {01}}

@article{CMS:2014pgm,
    author = "Chatrchyan, Serguei and others",
    collaboration = "CMS",
    title = "{Description and Performance of Track and Primary-Vertex Reconstruction with the CMS Tracker}",
    eprint = "1405.6569",
    archivePrefix = "arXiv",
    primaryClass = "physics.ins-det",
    reportNumber = "CMS-TRK-11-001, CERN-PH-EP-2014-070",
    doi = "10.1088/1748-0221/9/10/P10009",
    journal = "JINST",
    volume = "9",
    number = "10",
    pages = "P10009",
    year = "2014"
}

@article{NNPDF:2014otw,
    author = "Ball, Richard D. and others",
    collaboration = "NNPDF",
    title = "{Parton distributions for the LHC Run II}",
    eprint = "1410.8849",
    archivePrefix = "arXiv",
    primaryClass = "hep-ph",
    reportNumber = "EDINBURGH-2014-15, IFUM-1034-FT, CERN-PH-TH-2013-253, OUTP-14-11P, CAVENDISH-HEP-14-11",
    doi = "10.1007/JHEP04(2015)040",
    journal = "JHEP",
    volume = "04",
    pages = "040",
    year = "2015"
}

@article{Dobbs:2001ck,
    author = "Dobbs, Matt and Hansen, Jorgen Beck",
    title = "{The HepMC C++ Monte Carlo event record for High Energy Physics}",
    reportNumber = "ATL-SOFT-2000-001",
    doi = "10.1016/S0010-4655(00)00189-2",
    journal = "Comput. Phys. Commun.",
    volume = "134",
    pages = "41--46",
    year = "2001"
}

@article{deFavereau:2013fsa,
    author = "de Favereau, J. and Delaere, C. and Demin, P. and Giammanco, A. and Lema{\^\i}tre, V. and Mertens, A. and Selvaggi, M.",
    collaboration = "DELPHES 3",
    title = "{DELPHES 3, A modular framework for fast simulation of a generic collider experiment}",
    eprint = "1307.6346",
    archivePrefix = "arXiv",
    primaryClass = "hep-ex",
    doi = "10.1007/JHEP02(2014)057",
    journal = "JHEP",
    volume = "02",
    pages = "057",
    year = "2014"
}

@article{Bierlich:2022pfr,
    author = "Bierlich, Christian and others",
    title = "{A comprehensive guide to the physics and usage of PYTHIA 8.3}",
    eprint = "2203.11601",
    archivePrefix = "arXiv",
    primaryClass = "hep-ph",
    reportNumber = "LU-TP 22-16, MCNET-22-04, FERMILAB-PUB-22-227-SCD",
    doi = "10.21468/SciPostPhysCodeb.8",
    journal = "SciPost Phys. Codeb.",
    volume = "2022",
    pages = "8",
    year = "2022"
}

@article{Alwall:2014hca,
    author = "Alwall, J. and Frederix, R. and Frixione, S. and Hirschi, V. and Maltoni, F. and Mattelaer, O. and Shao, H. -S. and Stelzer, T. and Torrielli, P. and Zaro, M.",
    title = "{The automated computation of tree-level and next-to-leading order differential cross sections, and their matching to parton shower simulations}",
    eprint = "1405.0301",
    archivePrefix = "arXiv",
    primaryClass = "hep-ph",
    reportNumber = "CERN-PH-TH-2014-064, CP3-14-18, LPN14-066, MCNET-14-09, ZU-TH-14-14",
    doi = "10.1007/JHEP07(2014)079",
    journal = "JHEP",
    volume = "07",
    pages = "079",
    year = "2014"
}

@article{ATLAS:2017bcq,
    author = "The ATLAS collaboration",
    title = "{Optimisation and performance studies of the ATLAS $b$-tagging algorithms for the 2017-18 LHC run}",
    reportNumber = "ATL-PHYS-PUB-2017-013",
    month = "7",
    year = "2017",
    url  = "https://cds.cern.ch/record/2273281"
}

@article{ATLAS:2015prs,
    author = "The ATLAS collaboration",
    title = "{Performance and Calibration of the JetFitterCharm Algorithm for c-Jet Identification}",
    reportNumber = "ATL-PHYS-PUB-2015-001",
    month = "1",
    year = "2015",
    url     = "https://cds.cern.ch/record/1980463"
}

@article{Zhang:2013xya,
    author = "Zhang, Cen and Maltoni, Fabio",
    title = "{Top-quark decay into Higgs boson and a light quark at next-to-leading order in QCD}",
    eprint = "1305.7386",
    archivePrefix = "arXiv",
    primaryClass = "hep-ph",
    reportNumber = "CP3-13-26",
    doi = "10.1103/PhysRevD.88.054005",
    journal = "Phys. Rev. D",
    volume = "88",
    pages = "054005",
    year = "2013"
}

@article{Mele:1998ag,
    author = "Mele, B. and Petrarca, S. and Soddu, A.",
    title = "{A New evaluation of the t ---{\ensuremath{>}} cH decay width in the standard model}",
    eprint = "hep-ph/9805498",
    archivePrefix = "arXiv",
    reportNumber = "ROME1-1207-98",
    doi = "10.1016/S0370-2693(98)00822-3",
    journal = "Phys. Lett. B",
    volume = "435",
    pages = "401--406",
    year = "1998"
}

@article{CMS:2021yhb,
    author = "Tumasyan, Armen and others",
    collaboration = "CMS",
    title = "{Search for long-lived particles produced in association with a Z boson in proton-proton collisions at $ \sqrt{s} $ = 13 TeV}",
    eprint = "2110.13218",
    archivePrefix = "arXiv",
    primaryClass = "hep-ex",
    reportNumber = "CMS-EXO-20-003, CERN-EP-2021-198",
    doi = "10.1007/JHEP03(2022)160",
    journal = "JHEP",
    volume = "03",
    pages = "160",
    year = "2022"
}

@misc{cms_twiki_DA,
  author = {Thaigo Tomei},
  title = {{CMS Twiki: Offline Primary Vertex Production}},
  howpublished = "\url{https://twiki.cern.ch/twiki/bin/view/CMSPublic/SWGuideOfflinePrimaryVertexProduction#ReviewStatus}",
  year = {2020}
}

@article{DA_1,
  author={Rose, K.},
  journal={Proceedings of the IEEE}, 
  title={Deterministic annealing for clustering, compression, classification, regression, and related optimization problems}, 
  year={1998},
  volume={86},
  number={11},
  pages={2210-2239},
  doi={10.1109/5.726788}}

@article{CMS:2020iwv,
    author = "Sirunyan, Albert M and others",
    collaboration = "CMS",
    title = "{Search for long-lived particles using displaced jets in proton-proton collisions at $\sqrt{s} = $ 13 TeV}",
    eprint = "2012.01581",
    archivePrefix = "arXiv",
    primaryClass = "hep-ex",
    reportNumber = "CMS-EXO-19-021, CERN-EP-2020-202",
    doi = "10.1103/PhysRevD.104.012015",
    journal = "Phys. Rev. D",
    volume = "104",
    number = "1",
    pages = "012015",
    year = "2021"
}

@article{LHCO:2021,
    author = "Kasieczka, Gregor and others",
    title = "{The LHC Olympics 2020 a community challenge for anomaly detection in high energy physics}",
    eprint = "2101.08320",
    archivePrefix = "arXiv",
    primaryClass = "hep-ph",
    doi = "10.1088/1361-6633/ac36b9",
    journal = "Rept. Prog. Phys.",
    volume = "84",
    number = "12",
    pages = "124201",
    year = "2021"
}

@article{Feickert:2021ajf,
    author = "Feickert, Matthew and Nachman, Benjamin",
    title = "{A Living Review of Machine Learning for Particle Physics}",
    eprint = "2102.02770",
    archivePrefix = "arXiv",
    primaryClass = "hep-ph",
    month = "2",
    year = "2021"
}

@article{Karagiorgi:2021ngt,
    author = "Karagiorgi, Georgia and Kasieczka, Gregor and Kravitz, Scott and Nachman, Benjamin and Shih, David",
    title = "{Machine Learning in the Search for New Fundamental Physics}",
    eprint = "2112.03769",
    archivePrefix = "arXiv",
    primaryClass = "hep-ph",
    month = "12",
    year = "2021"
}

@article{ATLAS:2023ixc,
    author = "Aad, Georges and others",
    collaboration = "ATLAS",
    title = "{Search for New Phenomena in Two-Body Invariant Mass Distributions Using Unsupervised Machine Learning for Anomaly Detection at s=13{\,}{\,}TeV with the ATLAS Detector}",
    eprint = "2307.01612",
    archivePrefix = "arXiv",
    primaryClass = "hep-ex",
    reportNumber = "CERN-EP-2023-112",
    doi = "10.1103/PhysRevLett.132.081801",
    journal = "Phys. Rev. Lett.",
    volume = "132",
    number = "8",
    pages = "081801",
    year = "2024"
}

@article{ATLAS:2020iwa,
    author = "Aad, Georges and others",
    collaboration = "ATLAS",
    title = "{Dijet resonance search with weak supervision using $\sqrt{s}=13$ TeV $pp$ collisions in the ATLAS detector}",
    eprint = "2005.02983",
    archivePrefix = "arXiv",
    primaryClass = "hep-ex",
    reportNumber = "CERN-EP-2020-062",
    doi = "10.1103/PhysRevLett.125.131801",
    journal = "Phys. Rev. Lett.",
    volume = "125",
    number = "13",
    pages = "131801",
    year = "2020"
}

@misc{delphes_card,
  note = {\href{https://github.com/amandipde/Unsupervised_Learning/blob/main/Delphes_modifications/updated_CMS_card.tcl}{Link to the Delphes Card}}
}

@article{Chakraborty:2017mbz,
    author = "Chakraborty, Amit and Iyer, Abhishek M. and Roy, Tuhin S.",
    title = "{A Framework for Finding Anomalous Objects at the LHC}",
    eprint = "1707.07084",
    archivePrefix = "arXiv",
    primaryClass = "hep-ph",
    doi = "10.1016/j.nuclphysb.2018.05.019",
    journal = "Nucl. Phys. B",
    volume = "932",
    pages = "439--470",
    year = "2018"
}

@article{Collins:2021nxn,
    author = "Collins, Jack H. and Mart{\'\i}n-Ramiro, Pablo and Nachman, Benjamin and Shih, David",
    title = "{Comparing weak- and unsupervised methods for resonant anomaly detection}",
    eprint = "2104.02092",
    archivePrefix = "arXiv",
    primaryClass = "hep-ph",
    doi = "10.1140/epjc/s10052-021-09389-x",
    journal = "Eur. Phys. J. C",
    volume = "81",
    number = "7",
    pages = "617",
    year = "2021"
}
\end{document}